\documentclass[11pt]{article}
\usepackage[margin=1.2in]{geometry}
\usepackage{amsmath, amsthm, amssymb}
\usepackage{mathtools}
\usepackage{enumitem}
\usepackage{tikz}
\usetikzlibrary{positioning,calc,arrows.meta,decorations.pathreplacing}
\usepackage{algorithm}
\usepackage{algpseudocode}
\usepackage{float}
\usepackage[pdfencoding=auto, psdextra, colorlinks=true, allcolors=frameblue]{hyperref}
\usepackage[dvipsnames]{xcolor}
\usepackage[final, commandnameprefix=ifneeded]{changes}
\usepackage{ulem}
\usepackage{lineno}
\usepackage{cleveref}
\usepackage{thm-restate}
\newcommand{\eat}[1]{}

\usepackage{hyperref}
\hypersetup{
    colorlinks=true,
    linkcolor=red,
    filecolor=magenta,
    citecolor = blue,
    urlcolor=cyan,
    linktocpage,
}

\theoremstyle{plain}
\newtheorem{theorem}{Theorem}[section]
\newtheorem{lemma}[theorem]{Lemma}

\newtheorem{proposition}[theorem]{Proposition}

\theoremstyle{definition}

\newtheorem{observation}[theorem]{Observation}

\newcommand{\R}{\mathbb{R}}
\newcommand{\OPT}{\mathrm{OPT}}
\newcommand{\poly}{\mathrm{poly}}
\DeclareMathOperator{\cost}{cost}
\DeclareMathOperator{\aff}{aff}
\DeclareMathOperator{\Feasible}{Feasible}
\DeclareMathOperator{\Violation}{Violation}
\definecolor{frameblue}{RGB}{45,105,175}
\definecolor{orbitred}{RGB}{210,70,70}
\definecolor{flatgreen}{RGB}{70,150,110}
\definecolor{softgray}{RGB}{110,110,110}
\title{Fitting Euclidean Distances with Minimum Disagreements}
\definecolor{frameblue}{RGB}{0,32,96}
\definecolor{orbitred}{RGB}{220,45,55}

\definecolor{newblue}{RGB}{45,60,220}
\definecolor{orbitred}{RGB}{220,45,55}

\newcommand{\sujoy}[1]{Sujoy:\textcolor{purple}{#1}}

\date{}

\begin{document}

\author{
Sujoy Bhore\thanks{Department of Computer Science and Engineering, IIT Bombay, India. Email: \texttt{sujoy@cse.iitb.ac.in}. Supported in part by ANRF ARG-MATRICS, Grant 002465.}
\quad
Devdan Dey\thanks{Department of Computer Science and Engineering, IIT Bombay, India. Email: \texttt{mnz.devdan@gmail.com}.}
\quad
Arnaud de Mesmay\thanks{Univ Gustave Eiffel, CNRS, LIGM, F-77454 Marne-la-Vall\'{e}e, France. Email: \texttt{arnaud.de-mesmay@univ-eiffel.fr}. Supported by the ANR-SNF project SUGAR (ANR-25-CE40-0416) (SNF Grant number 200021E\_238147)}
\quad
Alantha Newman\thanks{ENS de Lyon, CNRS, LIP, Lyon, France. Email: \texttt{alantha.newman@ens-lyon.fr}.}
}

\maketitle

\begin{abstract}
We study \textsc{Euclidean Metric Violation Distance} (EMVD), where the input consists of a symmetric matrix $M$ of pairwise distances on a set $V$ of $n$ vertices and a target dimension $k$. A realization $r\colon V\to\mathbb{R}^k$ violates a pair $\{u,v\}$ if $\|r(u)-r(v)\|_2\ne M_{uv}$. The goal of the EMVD problem is to find a realization with the fewest violations.
 
The EMVD problem is known to be strongly NP-hard even on the line. 
We give a randomized polynomial-time approximation scheme for EMVD in every fixed dimension. The algorithm combines an additive approximation with a recursive procedure for instances with few violations.
We complement our approximation scheme with an inapproximability results for EMVD when $k$ is part of the input: we show that approximating EMVD within a factor of $c\log n$ is NP-hard for some $c>0$, and this hardness holds even when $k= n-1$.
\end{abstract}

\newpage
\setcounter{secnumdepth}{5}
\setcounter{tocdepth}{2} 
\tableofcontents
\newpage

%\tableofcontents
%\newpage

\section{Introduction}

In many problems in data analysis and optimization, a common starting point is a collection of objects together with pairwise distances. In clustering and facility location, for example, these distances determine the cost of assigning clients to centers. The structure of the distances can 
have algorithmic consequences. 
For \(k\)-median, the triangle inequality suffices for a constant-factor approximation~\cite{AryaEtAl04}, while having Euclidean distances in any fixed dimension allows for a polynomial-time approximation scheme~\cite{KolliopoulosRao07}. Imprecise distances obtained from measurements or estimates in a metric space, however, may violate the triangle inequality.
Given a table of such distances, what is the minimum number of entries we must discard so that the remaining distances extend to a metric in the desired class?

In this work, our goal is to find a metric in the target class that differs from the input distances on as few pairs as possible. Each such pair contributes one \emph{disagreement}, regardless of the size of the correction. This objective is natural when a few measurements may be arbitrarily inaccurate and we wish to preserve the remaining distances exactly.

\subparagraph*{Fitting general metrics, Ultrametrics, and Tree metrics.}
The most general instance of this problem is \textsc{Metric Violation Distance}, which asks for the fewest edits that restore all triangle inequalities. It was introduced by Fan, Raichel, and Van Buskirk~\cite{FanRaichelVanBuskirk18} (see also~\cite{brickell2008metric,gilbert2017if}), who gave an $O(\OPT^{1/3})$-approximation, and showed that the problem is at least as hard to approximate as Minimum Vertex Cover. Then, Cohen-Addad, Fan, Lee and de Mesmay~\cite{CohenAddadEtAl22} gave a randomized $O(\log n)$-approximation based on pivoting, and recently~\cite{BandyapadhyayEtAl26} obtained an $O(\log(\OPT))$-approximation by applying this algorithm to a kernel on $O(\OPT)$ vertices.

When the target class of metrics is more restrained, better approximations are known. Using the fact that fitting an ultrametric amounts to finding a hierarchy of nested clusters whose induced distances minimize disagreements, Cohen-Addad, Fan, Lee and de Mesmay~\cite{CohenAddadEtAl22} gave the first constant-factor approximation for \textsc{Ultrametric Violation Distance}. Then, Charikar and Gao~\cite{CharikarGao24} improved the factor to $5$, and An, Kao, Lee and Lee~\cite{AnEtAl25} achieved the same factor deterministically. For tree metrics, Kipouridis~\cite{Kipouridis23} showed that a $\rho$-approximation for ultrametric fitting yields a $6\rho$-approximation for tree-metric fitting, giving a factor of $30$. Both problems are APX-hard~\cite{CharikarGao24,Kipouridis23}.

\subparagraph*{Fitting Euclidean metrics.}
In this article, we aim at recovering a $k$-dimensional Euclidean metric, therefore all the correct distances must be realized simultaneously by a single configuration of points in the target space $\mathbb{R}^k$. This realization problem has been heavily studied under the name of \emph{distance geometry}, with foundational results dating back at least to Menger~\cite{menger1928untersuchungen} and arises in many applications such as sensor network localization and molecular conformation. We refer to the survey~\cite{LibertiEtAl14} for more background.

The \textsc{Euclidean Metric Violation Distance} (EMVD) was first studied by Bentert, Fomin, Golovach, Ramanujan and Saurabh~\cite{BentertEtAl25}, mostly from the perspective of parameterized algorithms and complexity. Its input is a symmetric matrix $M$ indexed by a set $V$ of $n$ vertices, where $M_{uv}$ is the specified distance between $u$ and $v$. A realization $r\colon V\to\mathbb{R}^k$ violates a pair $\{u,v\}$ if $\|r(u)-r(v)\|_2\ne M_{uv}$. We seek a realization with the fewest violations:
\[
  \cost(r)
  = \bigl|\bigl\{\{u,v\}\in\tbinom{V}{2} :
       \|r(u)-r(v)\|_2\ne M_{uv}\bigr\}\bigr|,
  \qquad
  \OPT = \min_{r\colon V\to\mathbb{R}^k}\cost(r).
\]
For our algorithmic results, the given lengths $M_{uv}$ are nonnegative rationals of bit length at most $\tau$ (or we can also accomodate some algebraic numbers, see below). In our hardness construction, we specify each length by its rational square $M_{uv}^2$. Since lengths are nonnegative, comparison with the given length or with its square gives the same set of violated pairs.

A classical characterization of Schoenberg~\cite{Schoenberg35} gives a polynomial-time algorithm to test whether $\OPT=0$. The article~\cite{BentertEtAl25} showed that computing $\OPT$ is strongly NP-hard even on the line with integer distances. They also gave an exact real-RAM algorithm that decides whether $\OPT\le b$ in time $(kb)^{O(k+b)}+n^{O(1)}$, thus showing that \textsc{Euclidean Metric Violation Distance} is fixed-parameter tractable in the dimension and the edit budget together. However, the approximability of this problem has remained mostly unexplored until now, in particular this question remained open.

\begin{quote}\itshape
Does Euclidean Metric Violation Distance admit a PTAS for every fixed dimension $k$? What approximation ratio is achievable in polynomial time when $k$ is part of the input?
\end{quote}

Variants of \textsc{Euclidean Metric Violation Distance} have also been studied with different cost functions. Anderson, Bakshi, and Hopkins~\cite{AndersonBakshiHopkins26} gave an additive approximation scheme for the objective of minimizing the sum of squared errors in the pairwise distance. Note that this is incomparable with our cost function for \textsc{Euclidean Metric Violation Distance}: A realization can have arbitrarily small total squared error and still violate all $\binom{n}{2}$ pairs. This problem is related to \emph{multidimensional scaling}, which is a widely popular tool used in data visualization; we refer, for example, to~\cite {demaine2021multidimensional} and the references therein.

\subsection{Our Results}

Our main result is a randomized polynomial-time approximation scheme for \textsc{Euclidean Metric Violation Distance} in fixed dimension.

\begin{restatable}[Multiplicative PTAS]{theorem}{multiplicative}
\label{thm:main}
For any $\varepsilon>0$, there is a randomized algorithm that, given an instance of \textsc{Euclidean Metric Violation Distance} with $n$ vertices and entries of bit length at most $\tau$, returns a realization in $\mathbb{R}^k$ of cost at most $(1+\varepsilon)\OPT$ with probability at least $2/3$, in time $\poly_{k,\varepsilon}(n,\tau)$.
\end{restatable}

The proof of Theorem~\ref{thm:main} works by first obtaining an \emph{additive} approximation scheme, and then applying a special recursive procedure tailored to solving instances with few violations. We state the result for the additive approximation scheme separately, since the techniques are somewhat specific and the result might be useful on its own.

\begin{restatable}[Additive PTAS]{theorem}{additive}
\label{thm:mainadditive2}
For any $\eta>0$, there is a randomized algorithm that, given an instance of \textsc{Euclidean Metric Violation Distance} with $n$ vertices and entries of bit length at most $\tau$, returns a realization in $\mathbb{R}^k$ of cost at most $\OPT+\eta n^2$ with probability at least $2/3$, in time $\poly_{k,\eta}(n,\tau)$.
\end{restatable}

Our algorithms rely on results in real algebraic geometry as a black-box and can also handle seamlessly inputs of bounded algebraic complexity, e.g., $\sqrt{m}$ where the bit length of $m$ is bounded by $\tau$ (see Section~\ref{sec:prelims} and Appendix~\ref{A:algebraic}).

\smallskip
We complement our approximation scheme with an inapproximability result for EMVD when $k$ is part of the input.
The proof can be found in Section~\ref{sec:euclidean-log-hardness}.  It uses a reduction from exact Set Cover and is similar to the hardness proof used in \cite{CohenAddadEtAl24}.

\begin{restatable}[Lower Bound]{theorem}{lowerbound}\label{thm:euclidean-log-hardness}
There is an absolute constant $c>0$ for which it is NP-hard to approximate the optimal value of an instance of \textsc{Euclidean Metric Violation Distance} in $\mathbb{R}^k$ within a factor of $c\log n$, when $k$ is part of the input. This holds even when $k=n-1$ and all input squared distances are nonnegative integers of magnitude $O(n)$.
\end{restatable}

\bigskip 
\noindent\textbf{Concurrent and independent work.}
While this paper was under submission, we became aware of
concurrent and independent work by Fan~\cite{Fan26}, who also obtained a PTAS for EMVD in every fixed
dimension.

\subsection{Technical Overview} 

\subparagraph*{Additive Approximation.} 
In order to obtain our additive approximation, the starting idea comes from the work of Cohen-Addad, Fan, Ghoshal, Lee, de Mesmay, Newman and Wang~\cite{CohenAddadEtAl24} on $\ell_0$ low-rank approximation. It consists in viewing an instance of \textsc{Euclidean Metric Violation Distance} as a Constraint Satisfaction Problem (henceforth denoted as CSP, we refer to the preliminaries for a primer on those): each vertex to place is a variable, the possible placements in $\mathbb{R}^k$ form the alphabet and the constraints to satisfy are the distance constraints indicated by the matrix $M$. There are a host of efficient algorithms to solve finite CSPs with additive error $\eta n^2$, but the peculiarity in our case, as in~\cite{CohenAddadEtAl24}, is that the alphabet is infinite. Therefore, the main task is to reduce this alphabet to a finite size.

Our approach starts by sampling. Roughly speaking, we first show that we can sample a set $S$ of vertices of size $s=O_{k,\eta}(1)$ so that most vertices have at least $k+1$ correct distances to vertices in $S$. Then we first explain the main idea in a particular case: we say that a solution to an \textsc{Euclidean Metric Violation Distance} instance is \emph{fully nondegenerate} if every $(k+1)$-tuple of the solution affinely spans $\mathbb{R}^k$.  Then, assuming we can figure out the optimal placement of the vertices in the sample, for a vertex $v$ not in $S$, a set of $k+1$ distance constraints, coupled with the fully nondegenerate assumption, enforces a unique possible placement for $v$ in $\mathbb{R}^k$. Therefore, we can reduce the problem of placing the vertices in $\mathbb{R}^k$ to the problem of deciding which $(k+1)$-tuple of vertices in $S$ they have correct distances to. This choice of $k+1$ vertices can be seen as an alphabet of size $O_{k,\eta}(1)$, and then we can define a finite-alphabet CSP based on this alphabet that faithfully represents our \textsc{Euclidean Metric Violation Distance} problem. 

However, even after guessing which distance constraints within the sample are correct, there might be a continuum of different, unequivalent, realizations of the vertices in $S$. And further difficulties start to appear when the optimal solutions are allowed to be degenerate: for instance, if $k+1$ points lie on a line in $\mathbb{R}^k$, distance constraints to these $k$ points no longer specify a single point but a whole $(k-2)$-dimensional sphere. Similar issues were present in~\cite{CohenAddadEtAl24}, but the linear algebraic structure of the problem allowed the authors to solve them by completely classifying sets of solutions and encoding their dependencies using matroids. In our setting, attempting to classify the loci of points realizing specific collections of distance constraints in $\mathbb{R}^k$ immediately leads to delicate questions of combinatorial rigidity. These questions are relatively well understood in $\mathbb{R}^2$ due to the theory of Laman graphs~\cite{Laman70}, and in that case an approach similar to that of~\cite{CohenAddadEtAl24} can be carried out, but this immediately breaks down in higher dimensions. 

Instead, we follow a more abstract, algebraic road. Instead of attempting to find the correct placement of the vertices in $S$, we will consider their entire realization space, which forms a (semi)algebraic variety. Then for a point $v$ not in $S$, we still want to describe its position via a set of constraints to points in $S$. This is encoded in what we call \emph{labels}, which for technical reasons will need to encode affine constraints in addition to just distance constraints. Then the key observation is that whether a distance constraint between two points $v_1$ and $v_2$, whose positions are constrained by labels, is always satisfied, can be expressed as an algebraic predicate over the realization space of the sample vertices. This allows us to leverage real-algebraic geometry algorithms à la Basu, Pollack and Roy~\cite{basu1997computing}, and thus to completely map out how this realization space is partitioned by the truth values of these predicates. One can then distinguish and enumerate all the meaningfully different placements of the vertices in $S$, and the approach handles seamlessly the cases where the realization spaces are not unique, allowing us to reduce to a finite-alphabet CSP purely from this algebraic data. By working entirely at the level of the real semi-algebraic geometry, our approach is fairly robust and general and we believe that it could be applied to other problems that can be formulated as CSPs over the reals (in particular it can be applied roughly identically to obtain an arguably simpler additive PTAS for $\ell_0$-Low Rank Approximation~\cite{CohenAddadEtAl24}).

\subparagraph*{From an additive to a multiplicative approximation.}
To turn the additive PTAS of Theorem~\ref{thm:mainadditive2} into a $(1+\varepsilon)$-approximation, observe first that instances with a large optimum are immediate. If $\OPT \ge \delta n^2$ for a constant $\delta = \delta(k,\varepsilon) > 0$, then running the additive algorithm with accuracy $\eta = \varepsilon\delta$ already yields a realization of cost at most $\OPT + \varepsilon\delta n^2 \le (1+\varepsilon)\OPT$. Therefore, the main difficulty lies in the  $\OPT < \delta n^2$ case, where almost all distance constraints are satisfied in the optimal realization.

We focus on this case and fix an optimal realization $\sigma$ which is unknown to the algorithm. As for the additive approximation, it is helpful to first consider the easier case of a fully nondegenerate instance, where every $(k+1)$-tuple of the optimal solution affinely spans $\mathbb{R}^k$. In that case, if we correctly place $k+1$ vertices, then their distance constraints induce a \emph{unique} position for all other vertices. Therefore, we are in a situation very close to a finite-alphabet Min-CSP, and we can apply an algorithm similar to the framework developed by Karpinski and Schudy~\cite{karpinski2009linear} in that setting (see also~\cite{meot2023voting}): we iterate over all possible choices of $k+1$ vertices, which we call a \emph{frame}, and use this frame to place all the other vertices, and then apply a \emph{second} optimization step where each vertex gets adjusted to minimize the violated constraints with each other vertex. In a nutshell, the first placement allows for an $O(\delta)$- fraction of misplaced vertices, while the second optimization step, using this placement as a guide, reduces the number of violated constraints to the required bound.

\begin{figure}[t]
    \centering
    \def\svgwidth{12cm}
    %% Creator: Inkscape 1.2.2 (b0a8486541, 2022-12-01), www.inkscape.org
%% Accompanies image file 'orbit.pdf' (pdf, eps, ps)
\begingroup%
  \makeatletter%
  \providecommand\color[2][]{%
    \errmessage{(Inkscape) Color is used for the text in Inkscape, but the package 'color.sty' is not loaded}%
    \renewcommand\color[2][]{}%
  }%
  \providecommand\transparent[1]{%
    \errmessage{(Inkscape) Transparency is used (non-zero) for the text in Inkscape, but the package 'transparent.sty' is not loaded}%
    \renewcommand\transparent[1]{}%
  }%
  \providecommand\rotatebox[2]{#2}%
  \newcommand*\fsize{\dimexpr\f@size pt\relax}%
  \newcommand*\lineheight[1]{\fontsize{\fsize}{#1\fsize}\selectfont}%
  \ifx\svgwidth\undefined%
    \setlength{\unitlength}{501.61165284bp}%
    \ifx\svgscale\undefined%
      \relax%
    \else%
      \setlength{\unitlength}{\unitlength * \real{\svgscale}}%
    \fi%
  \else%
    \setlength{\unitlength}{\svgwidth}%
  \fi%
  \global\let\svgwidth\undefined%
  \global\let\svgscale\undefined%
  \makeatother%
  \begin{picture}(1,0.32908697)%
    \lineheight{1}%
    \setlength\tabcolsep{0pt}%
    \put(0,0){\includegraphics[width=\unitlength,page=1]{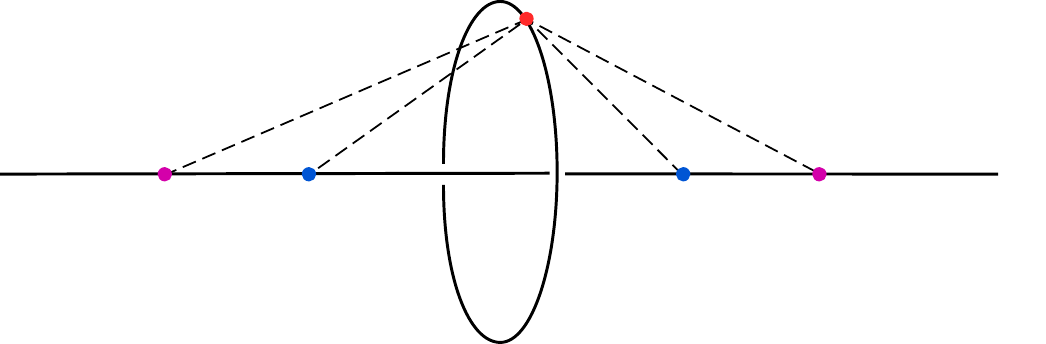}}%
    \put(0.95179925,0.1757199){\color[rgb]{0,0,0}\makebox(0,0)[lt]{\lineheight{1.25}\smash{\begin{tabular}[t]{l}$A$\end{tabular}}}}%
  \end{picture}%
\endgroup%

    \caption{In $\mathbb{R}^3$, the set of points (red) satisfying distance constraints to two points (blue) on a line $A$ is a one-dimensional circle orthogonal to this line, which we call an \emph{orbit}. Adding additional points on the line (purple) does not change the orbit.}
    \label{F:orbit}
\end{figure}

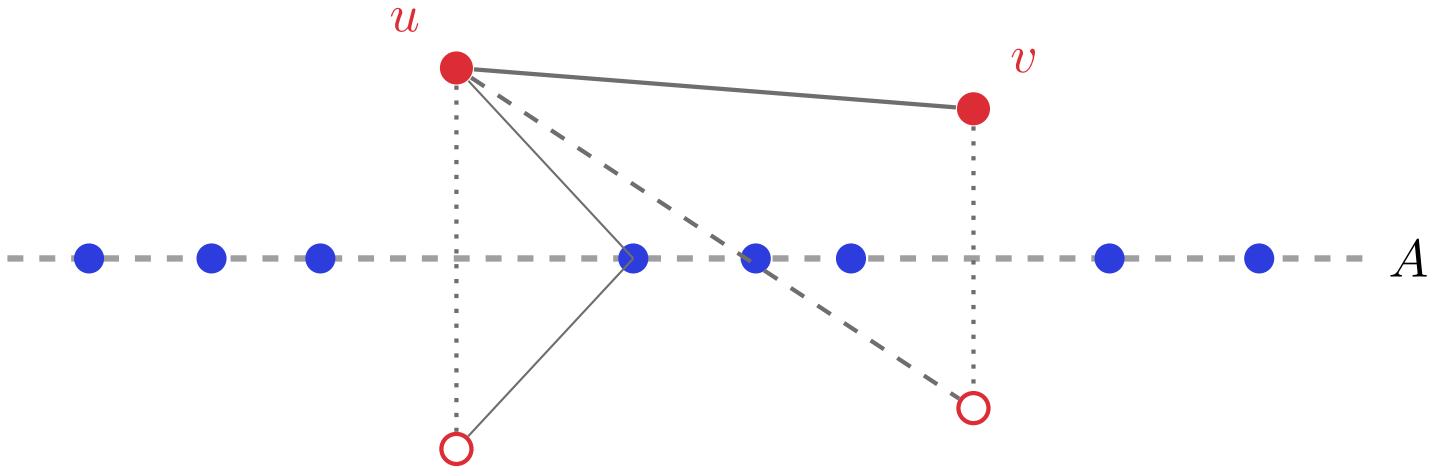
\begin{figure}[t]
\centering
\begin{tikzpicture}[scale=0.9,every node/.style={font=\small},rec/.style={circle,fill=newblue,inner sep=2pt},opt/.style={circle,fill=orbitred,inner sep=2.2pt},mir/.style={circle,draw=orbitred,thick,fill=white,inner sep=2pt}]
\draw[gray!75,very thick,dashed] (-5,0)--(5,0);
\node[right] at (5,0) {$A$};
\foreach \x in {-4.4,-3.5,-2.7,-0.4,0.5,1.2,3.1,4.2} \node[rec] at (\x,0) {};
\node[opt] (u1) at (-1.7,1.4) {};
\node[mir] (u2) at (-1.7,-1.4) {};
\node[opt] (v1) at (2.1,1.1) {};
\node[mir] (v2) at (2.1,-1.1) {};
\draw[dotted,softgray,thick] (u1)--(u2);
\draw[dotted,softgray,thick] (v1)--(v2);
\node[text=orbitred,above left=1pt of u1] {$u$};
\node[text=orbitred,above right=1pt of v1] {$v$};
\draw[softgray] (-0.4,0)--(u1);
\draw[softgray] (-0.4,0)--(u2);
\draw[softgray,thick] (u1)--(v1);
\draw[softgray,thick,dashed] (u1)--(v2);
\end{tikzpicture}
\caption{In $\mathbb{R}^2$, after all the vertices on the line $A$ have been placed, there remains to place points outside the line like $u$ and $v$: for each of them the orbit consists of two possible locations (a 0-dimensional sphere). This is done by applying the same algorithm recursively, subject to these orbit constraints.}
\label{fig:lineintro}
\end{figure}

Here again, the situation gets more delicate when degeneracies are allowed. We show that we can focus on the following model case: there exists a flat $A$ (an affine-dimensional subspace) of dimension $a \le k$ and a threshold $\kappa >0$ such that every proper subflat of $A$ misses at least a $\kappa$-fraction of the optimal points on $A$, while the number of vertices placed outside $A$ by $\sigma$ is small compared with $\kappa n$. In this situation, we can first place the vertices within $A$ by applying the same algorithm as before by identifying a frame of $a+1$ vertices and optimizing in two steps within the flat $A$. Then there remains to place the vertices outside of $A$. Each of them is constrained by the distances to the frame, and thus they lie in what we call an \emph{orbit} (see Figure~\ref{F:orbit}). The key observation is that we can phrase the problem of placing each such vertex on its respective orbit while violating as few distance constraints as possible. This gives an \deleted{lower-dimensional} instance of EMVD on fewer vertices, with each vertex constrained to its orbit, see Figure~\ref{fig:lineintro}. This allows us to place these remaining vertices using the same algorithm, applied recursively. One difficulty that is glossed over in this sketch is that at every recursive stage, the flat $A$ and the vertices within are unknown and thus need to be guessed by the algorithm. Similar difficulties arise in the additive-to-multiplicative step for~\cite{CohenAddadEtAl24}, though the practical details differ significantly.

\section{Preliminaries}
\label{sec:prelims}

\subparagraph*{Euclidean and affine geometry.} Throughout the article we work within the $k$-dimensional affine space $\mathbb{R}^k$ endowed with the standard Euclidean metric. A \emph{rigid motion} is an isometry of $\mathbb{R}^k$, which might not necessarily preserve orientation. A \emph{flat} is an affine subspace of $\mathbb{R}^k$. The affine span of a set of points $P$ in $\mathbb{R}^k$, denoted by $\aff(P)$, is the inclusion-wise minimal flat containing the points of $P$. Given a flat $F$ of dimension $d$ and a set of $d+1$ points $W=p_1, \ldots p_{d+1}$ affinely spanning that flat, we call $W$ a \emph{frame} for $F$. For a point $q$ in $\mathbb{R}^k$ and a frame $W$ for a flat $F$, the \emph{orbit} of $q$ with respect to $W$ is \[
  O^W(q)=\{x\in\R^k \mid \|x-w\|=\|q-w\| \text{ for all } w\in W\}.
\]

Geometrically, if the frame is made of $d+1$ points, the orbit $O^W(q)$ is either the singleton $\{q\}$ if $q$ is in $F$, or a $(k-d-1)$-dimensional sphere, centered at a point $f$ in $F$ and lying in the flat orthogonal to $F$ at $f$, see Figure~\ref{F:orbit}.

\subparagraph*{Finite Constraint Satisfaction Problems.} A Constraint Satisfaction Problem (CSP) of arity $2$ consists of (i) a family of variables $V$, where each variable $v$ can take values within a given alphabet $\Sigma_v$ and (ii) a family of constraints between pairs of variables $(v_1,v_2)$, where each constraint is a subset of $\Sigma_{v_1} \times \Sigma_{v_2}$. An assignment is a map $\varphi: v \in V \rightarrow \Sigma_v$. We will also work with CSPs where the alphabet is allowed to vary for each variable, this can be easily modeled with a single common alphabet and a large number of violated constraints when the assignment of a vertex departs from its intended alphabet. In a \emph{Min-2-CSP}, the aim is to find an assignment minimizing the number of unsatisfied constraints, while in a \emph{Max-2-CSP} the aim is to find an assignment maximizing the number of satisfied constraints. In both cases, when the alphabet is finite, one can efficiently compute $\varepsilon n^2$-additive approximations (see for example Yaroslatvstev~\cite{Yar14} and Manurangsi-Raghavendra~\cite[Footnote~2]{manurangsi} for the current fastest known algorithms):

\begin{theorem}\label{thm:additiveCSP}
    There is an algorithm approximating any $2$-CSP problem over an alphabet of size $k$ within additive error $O(\varepsilon n^2)$ in time $\poly_{k,\varepsilon}(n)$.
\end{theorem}

\begin{figure}[ht]
    \centering
    \def\svgwidth{12cm}
    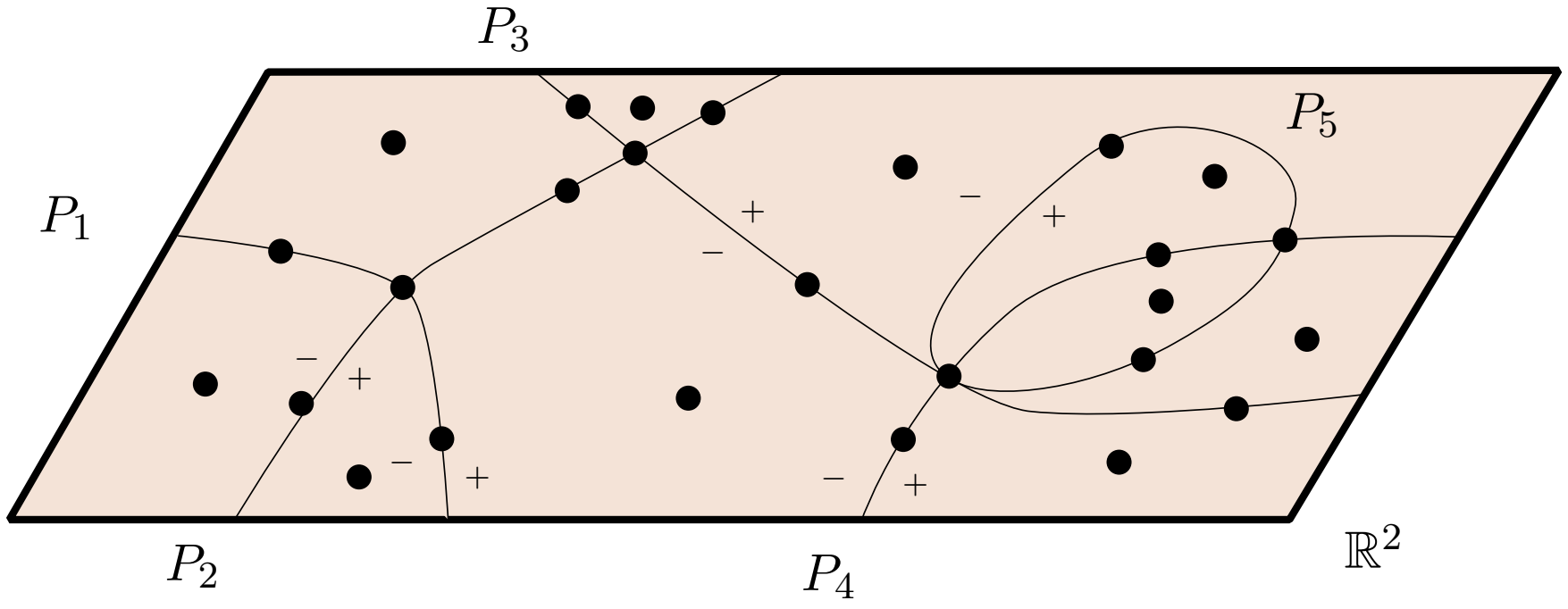
    \caption{A set of five polynomials $\mathcal{P}=\{P_1, \ldots, P_5\}$ over a subset of $\mathbb{R}^2$: each line is the zero set of a polynomial $P_i$, with the signs they take indicated locally around each line. A set of points encountering each cell is indicated.}
    \label{F:arrangement}
\end{figure}

\subparagraph*{Algorithms in real algebraic geometry.} Our algorithms, and in particular the additive approximation algorithm, rely heavily on algorithms in real algebraic geometry. We refer to the textbook of Basu, Pollack and Roy~\cite{basu1997computing} for an introduction to this area. In a nutshell, the model result that we use is that one can solve polynomial systems of equations over the reals with a fixed degree and number of variables in polynomial time. More subtly, given a family of real polynomials $\mathcal{P}$, still with a fixed degree and number of variables, we can enumerate in polynomial time one element in each \emph{cell} that they define, where a cell is a connected component in which the sign (in $\{-,0,+\}$) for each polynomial in $\mathcal{P}$ is the same, see Figure~\ref{F:arrangement} for an illustration. We refer to Appendix~\ref{A:algebraic} for more details.

\section{An additive approximation scheme for EMVD}
\label{sec:additive}

In this section, we prove the following theorem.

\additive*

We denote by $M$ the distance matrix in the input instance, by $OPT$ an optimal solution to \textsc{Euclidean MVD} and by $r$ an associated realization in $\mathbb{R}^k$. We denote by $G$ the $n$-vertex graph such that $(i,j)$ is an edge of $G$ if $M_{i,j}=OPT_{i,j}$.

\subparagraph*{Sampling.} We let $S$ denote a size $s$ sample of vertices drawn uniformly at random. For a vertex $v$, we denote by $H_v$ the affine span of its neighbors for the realization $r$: $H_v:= \aff(r(N(v)))$, and by $H_v^S$ the affine span of its neighbors in $S$ for the realization $r$: $H_v^S:=\aff(r(N(v)\cap S))$. We say that a vertex $v$ not in $S$ is \emph{controlled by $S$} if these two affine spans match: $H_v=H_v^S$.

\begin{lemma}\label{l:controlled}
    For any subset $S \subseteq V(G)$ of size $s\geq \frac{32k+128\log(16/\eta)}{\eta}$, with probability at least $3/4$, there exists a subgraph $G'$ of $G$ with $|E(G) \setminus E(G')| \leq (\eta/2) n^2$ such that $
    G'$ contains every edge incident to $S$ and every vertex outside of $S$ is controlled by $S$ in $G'$.    
\end{lemma}

\begin{proof}
    We fix $\delta=\eta/16$ and first analyze each vertex $v$ separately. We reveal vertices of the sample one at a time. At each time $t$, we have revealed a subset $S^t$ of the sample and we consider the affine span $H^t$ of the sampled vertices adjacent to $v$ revealed thus far: $H^t:=\aff(r(N(v)\cap S^t))$.
    If there are fewer than $\delta n$ vertices adjacent to $v$ and not in $H^t$, we say that $v$ is \emph{processed}. 
    Otherwise, we reveal one additional vertex, which with probability at least $\delta$ will enlarge the affine span by at least one dimension. At the start, $H^0=\emptyset$ which we consider to be of dimension $-1$, and therefore there are at most $k+1$ enlargements. Therefore, by a Chernoff bound, if $s$ is at least $2(k+1)/\delta$, $v$ will be processed before the end of the sampling with probability at least $1-e^{-\delta s/8}$. If $-\delta s /8\leq \log \delta$, this means that a vertex is still unprocessed once the sample has been fully revealed with probability at most $\delta$.

    Once the sample is fully revealed, we define $G'$ by keeping all the edges incident to at least one vertex in $S$, 
    as well as the edges $uv$ such that (i) $u$ belongs to the affine span of $N(v)\cap S$, and (ii) $v$ belongs to the affine span of 
    $N(u)\cap S$. 
    Discarded edges are therefore either adjacent to a vertex that is still unprocessed once the sample has been fully revealed, or are at most $\delta n$ around another vertex. By linearity of expectation, the expected number of discarded edges is at most $2\delta n^2$, and thus by Markov's inequality, with probability at least $3/4$ we discard at most $8\delta n^2=(\eta/2) n^2$ edges. Choosing the value $\frac{32k+128\log(16/\eta)}{\eta}$ satisfies all the constraints.
\end{proof}

In the following, we assume that we are in the favorable outcome of Lemma~\ref{l:controlled} and work with the resulting $G'$, and thus every vertex outside of $S$ is controlled by the sample in $G'$. The algorithm samples $S$ randomly, guesses $G'[S]$ (i.e., tries exhaustively all the possible graphs $G'[S]$), then we consider the \emph{realization space} of the sample $S$, i.e., the set of solutions to the equations $\|r(u)-r(v)\|=M_{uv}$ for $u,v \in S$ and $uv \in G'$, and denote this realization space by $B$. So each element of $z$ corresponds to a realization $r_z: S \rightarrow \mathbb{R}^k$.

\subparagraph*{Labels.} We distinguish two possible ways that a realization of the sample may influence the realization of a vertex $v$. For a subset $A \subseteq S$ of size at most $k+1$, we denote by $F_v^A(z)$ the set of possible placements of the vertex $v$ satisfying the distance constraints with $A$, i.e.:

\[F_v^A(z) =\{x \in \mathbb{R}^k \mid \forall a \in A, \|x-r_z(a)\|^2=M_{va}^2\}.\]

Less obviously, our algorithm also sometimes needs to enforce affine dependencies to subsets of vertices in the sample: for a set $T \subseteq S$ of size at most $k+1$, we write:

\[ F_v^{\aff(T)}(z) = \{ x \in \mathbb{R}^k \mid x \in \aff(r_z(T))\}.\]

We assemble these two dependencies in a \emph{label} $\lambda=(A,T_1, \ldots, T_\ell)$, where $\ell \leq k$, $A$, $T_1$, \ldots,  $T_\ell$ are all subsets of $S$ of size at most $k+1$, and define
\[F_v^\lambda(z)=F_v^{A}(z) \cap \bigcap_{i=1}^\ell F_v^{\aff(T_i)}(z).\]

For each vertex $v$ in the sample, we also define a \emph{trivial label} $\lambda(v)$, where $F_v^\lambda(z)=\{r_z(v)\}$.

The number of possible labels is clearly bounded by a function depending only on $s$ and $k$ and thus on $k$ and $\eta$. For each vertex $v$, there is at least one \emph{correct label} which we denote by $\lambda^*(v)$ and which we define as follows. If $v$ is in $S$, it is the trivial label. If $v$ is not in $S$, it is a (maximum) label for $v$ in the chosen realization $r$ of $OPT$. More precisely, we choose $A(v)$ to be a frame of $H_v$, and for each $u$ in $N_{G'}(v) \setminus S$, we consider the flat $H_u$ when $r(v)$ belongs to it. Since the intersection of two distinct flats reduces their dimension strictly, it suffices to consider at most $k$ of these flats, each of which is the affine span of at most $k+1$ vertices in the sample. These are the sets $T_1(v), \ldots, T_\ell(v)$ in the correct label $\lambda^*(v)=(A(v),T_1(v), \ldots T_\ell(v))$.

\subparagraph*{Predicates.} We now introduce two predicates which will allow us to partition the realization space $B$ depending on which labels are appropriate to place vertices and realize distances between them. The first predicate $\Feasible_{v,\lambda}(z)$ tests whether $v$ is compatible with a label $\lambda$ and the realization $z$ of the sample.

\[\Feasible_{v,\lambda} = \{z \in B \mid F_v^\lambda(z) \neq \emptyset\}\]

The second predicate $\Violation_{uv,\lambda,\mu}$ tests, for a realization $z$ in $B$, whether the distance constraint between $u$ and $v$ can be violated under the constraints of the labels $\lambda$ for $u$ and the label $\mu$ for $v$.

\[\Violation_{uv,\lambda,\mu} = \{z \in B \mid \exists x \in F_u^\lambda(z), \exists y \in F_v^\mu(z), \|x-y\|^2\neq M_{uv}^2\}\]

Now, we consider these two predicates for all possible choices of vertices $u$ and $v$ and of labels $\lambda$ and $\mu$. The total number of those predicates is $O_{k,\eta}(n^2)$ since there are $O_{k,\eta}(1)$ possible choices of labels, and thus the only choices that depend on $n$ are the choices of $u$ and $v$. 

We now analyze these predicates from the perspective of real algebraic geometry, referring to Appendix~\ref{A:algebraic} for the necessary background. Since the sets $F_v^{\lambda}$ are defined from polynomial constraints of degree $O_{k,\eta}(1)$, it follows from the definitions that each of these predicates defines a semi-algebraic subset of $B$ of degree $O_{k,\eta}(1)$. The predicates $\Violation_{uv,\lambda,\mu}$ feature $O_{k,\eta}(1)$ existential quantifiers, but one can apply quantifier elimination in time $O_{k,\eta}(1)$ for each of them to compute an equivalent quantifier-free polynomial description. Therefore we can consider the arrangement of the $O_{k,\eta}(n^2)$ semi-algebraic varieties in $B$ defined by all these predicates. And each cell is a connected component of the set of solutions $O_{k,\eta}(n^2)$ real algebraic (in)equations of degree $O_{k,\eta}(1)$ and where the coefficients have bit-length at most $\tau$. As explained in Appendix~\ref{A:algebraic}, standard algorithms in real algebraic geometry allow to bound the number of cells in this arrangement by $\poly_{k,\eta}(n)$, and allow to compute an element $z$ from each cell in time $\poly_{k,\eta}(n,\tau)$. 

\subparagraph*{Reducing to a finite-alphabet CSP.} For a realization $z$ in $B$, and we can now define a Min-2-CSP $\Gamma(z)$ where:
\begin{itemize}
    \item The set of variables is the set of vertices,
    \item The alphabet for each vertex $v$ in the sample is its trivial label $\lambda(v)$.
    \item The alphabet for each vertex $v$ not in the sample is the set of labels $\lambda$ for which $\Feasible_{v,\lambda}$ holds,
    \item for each pair of vertices $u$ and $v$ with assignments $\lambda(u)$ and $\lambda(v)$, there is a constraint that is violated exactly if $\Violation_{uv,\lambda(u),\lambda(v)}$ holds.
\end{itemize}

We denote by $z^*$ in $B$ the realization $r$ of $OPT$, restricted to $S$. This $z^*$ lies in one cell of our arrangement of semi-algebraic varieties, which we call the \emph{correct cell}. Since there are $\poly_{k,\eta}(n)$ cells, we can assume that our algorithm successfully guesses the correct cell. The following key lemma connects the constraint satisfaction problems $\Gamma(z)$ to our \textsc{Euclidean MVD} instance.

\begin{lemma}\label{l:correctcell}
    Any solution of $\Gamma(z)$ of value $V$ corresponds to a solution of our instance of \textsc{Euclidean MVD} with value $V_{EMVD}\leq V$. If $z$ lies in the correct cell, the optimal solution of $\Gamma(z)$ corresponds to a solution of our instance of \textsc{Euclidean MVD} of value $V_{EMVD} \leq V(\Gamma(z)) \leq OPT+(\eta/2) n^2$.
\end{lemma}

\begin{proof}
    For any solution $Sol$ of $\Gamma(z)$ of value $V$, one obtains a solution of our instance of \textsc{Euclidean MVD} by realizing each vertex $v$ of the sample at $r_z(v)$, and picking for each other vertex $v$ an arbitrary realization (which, by a slight abuse of notation, we also denote by $r_z(v)$) in $F_v^{\lambda(v)}(z)$, where $\lambda(v)$ is the assignment of $v$ in $Sol$. By definition of the predicate $\Violation_{uv,\lambda,\mu}$, the number of distance constraints violated by this realization is at most $V$. There remains to upper bound this value by $OPT+(\eta/2) n^2$.

    Let us consider the realization $z^*$ of $S$ corresponding to $OPT$. As defined above, for each vertex $v$, there is a correct label $\lambda^*(v)$ describing the distance and affine constraints satisfied by $v$ in $OPT$. For an edge $uv$ in $G'$, we want to prove that $\Violation_{uv,\lambda^*(u),\lambda^*(v)}$ is not satisfied by $z^*$. 
    
    \begin{itemize}
        \item If $u$ and $v$ are in the sample set, this is immediate since the trivial labels enforce realizations at $r(u)$ and $r(v)$. 
        \item If only one of them, say $u$, is in the sample set, then by Lemma~\ref{l:controlled}, $v$ is controlled by $S$ and thus $u$ is realized in $H_v=H_v^S$. Furthermore, the choice of correct label enforces distance constraints from $v$ to a frame $A(v)$ spanning $H_v$. Geometrically, this amounts to placing $v$ on an orbit $O(v)$ around $H_v$. It follows that for any point $w$ realized in $H_v$, the distance $\|w-y\|$ is the same for any $y$ on this orbit $O(v)$. This holds in particular for $u$ which is realized in $H_v$. Thus any realization respecting the correct label enforces the distance between $u$ and $v$, and thus the predicate $\Violation_{uv,\lambda^*(u),\lambda^*(v)}$ does not hold.
    \item If neither of them are in the sample set, a similar argument is invoked for both $u$ and $v$. By Lemma~\ref{l:controlled}, both $u$ and $v$ are controlled by $S$, and thus in the optimal realization $r$, $u$ is realized in $H_v=H_v^S$ and $v$ is realized in $H_u=H_u^s$. Furthermore, for the vertex $v$, the choice of correct label enforces distance constraints to a frame $A(v)$ spanning $H_v$. Geometrically, this amounts as before to placing $v$ on an orbit $O(v)$ around $H_v$. It follows that for any point $w$ realized in $H_v$, the distance $\|w-y\|$ is the same for any $y$ on this orbit $O(v)$. Symmetrically, $u$ is constrained by the correct label to be placed on some orbit $O(u)$, and any point on that orbit has the same distance to a point in $H_u$. Since $u$ is realized in $H_v$ and $v$ is realized in $H_u$ by $r$, it follows that $z^*$ does not satisfy the predicate $\Violation_{uv,\lambda^*(u),\lambda^*(v)}$: indeed, any choice of realizations of $u$ in $H_v$ and $v$ in $H_u$ that satisfy the distance constraints in $A(u)$ and $A(v)$ will have the correct distance between $r(u)$ and $r(v)$.
\end{itemize}

Let us emphasize that in this last two items, $u$ being realized in $H_v$ (and $v$ being realized in $H_u$) is crucial for the argument to work: this is the reason why we work with labels enforcing affine constraints in addition to distance constraints.

Since $z$ is in the same cell as $z^*$, the predicate $\Violation_{uv,\lambda^*(u),\lambda^*(v)}$ is unsatisfied by $z$, and thus the distance constraint between $u$ and $v$ is satisfied by $r_z$, irrespective of the chosen realization. Thus any distance constraint violated in $r_z$ is either also violated by $OPT$ or corresponds to an edge in $E(G) \setminus E(G')$. By Lemma~\ref{l:controlled}, there are at most $(\eta/2) n^2$ edges in $E(G) \setminus E(G')$, which concludes the proof.
    \end{proof}

We are now ready to prove Theorem~\ref{thm:mainadditive2}.

\begin{proof}[Proof of Theorem~\ref{thm:mainadditive2}]
    The algorithms consist of the following steps:
    \begin{enumerate}
        \item We draw a sample $S$ uniformly of size $s=\frac{32k+128\log(16/\eta)}{\eta}$. By Lemma~\ref{l:controlled}, with probability at least $3/4$, there exists a graph $G'$ with $|E(G) \setminus E(G')| \leq (\eta/2) n^2$, where every vertex oustide $S$ is controlled by the sample $S$.
        \item We guess the graph $G'[S]$, which takes at most $2^{\binom{s}{2}}$ guesses.
        \item We compute the arrangement in the realization space $B$ of the sample defined by the semi-algebraic predicates $\Feasible_{v,\lambda}$ and $\Violation_{u,v,\lambda,\mu}$, and enumerate one element in each cell. As explained in Section~\ref{sec:prelims}, using real algebraic geometry algorithms , this can be done in time $\poly_{k,\eta}(n,\tau)$.
        \item For an element $z$ in each cell, we define the Min-2-CSP $\Gamma(z)$ and solve it up to additive precision $(\eta/2) n^2$ in time $\poly_{k,\eta}(n)$ using Theorem~\ref{thm:additiveCSP}.
        \item We output the solution with the smallest value.
    \end{enumerate}
By the first half of Lemma~\ref{l:correctcell}, the solution that we obtain corresponds to a solution of the our \textsc{Euclidean MVD} instance of at most the same value. Furthermore, one of the cells that is enumerated is the correct cell, and by the second half of Lemma~\ref{l:correctcell}, this value is then bounded by $OPT+(\eta/2)n^2$. Combining the two additive $(\eta/2) n^2$ errors concludes the proof.    
\end{proof}

\section{A Multiplicative Approximation Scheme for EMVD}
\label{sec:mult}

This section turns the additive algorithm into a multiplicative one.  We fix a dimension $k\ge1$ and an accuracy $0<\varepsilon\le1$ for the rest of the section.
We count violations only between distinct vertices, so we set the
diagonal entries of $M$ to zero.
We use the additive approximation algorithm of \Cref{thm:mainadditive2} with a success probability of at least $2/3$.

\multiplicative*

\subsection{Overview of the Algorithm and Analysis}

As explained in the introduction, we distinguish two regimes: when $\OPT \geq \delta n^2$, which we call the \emph{dense} case, the additive approximation yields a multiplicative approximation, so we focus on the other case, which we call the \emph{geometric} case, where $OPT<\delta n^2$. Fix an optimal realization $\sigma : V \to \mathbb{R}^k$, which is unknown to the algorithm. The algorithm aims to recover the exact positions of at least a $(1-\varepsilon)$-fraction of vertices in $\sigma$ up to a single global rigid motion (an isometry of $\mathbb{R}^k$). Note that in $\sigma$, almost all points may lie on a lower-dimensional \emph{flat} (an affine subspace). For example, an
optimal realization in $\mathbb{R}^2$ may place almost all vertices
on one line. Specifically, there exists a flat  $A$ of dimension $a \le k$ (possibly $A=\mathbb{R}^k$) and a threshold $\kappa > 0$ such that every proper subflat of $A$ misses at least a $\kappa$-fraction of the optimal points on $A$, while the number of vertices placed outside $A$ by $\sigma$ is small compared with $\kappa n$ (see \Cref{lem:dominant}).
\deleted{The flat $A$ may be all of $\mathbb{R}^k$.\sujoy{last line reads disconnected}}

\subparagraph*{The Algorithm.} Since $\OPT < \delta n^2$, almost every vertex has few wrong distances in $\sigma$. Thus there exist $a+1$ vertices whose optimal positions span $A$, all input distances among them match $\sigma$, and each has few wrong distances to the rest. 
However, the algorithm knows neither $a$ nor which set of $a+1$ vertices has these properties. Therefore, for each dimension $a\le k$, it tries to place each ordered $(a+1)$-tuple of vertices so that the positions span an $a$-dimensional
flat and realize all input distances within the tuple. We call a tuple placed in this way a \emph{frame}. Each valid frame yields a candidate realization, and the algorithm outputs the cheapest one (see \Cref{alg:solve}, which calls \Cref{alg:geometric} for each frame). Let us focus on the guess that picks this
cheap frame. Because their pairwise distances match $\sigma$, this frame agrees with $\sigma$ up to a rigid motion, so its flat aligns with $A$. For any other non-frame vertex $v$, its
\emph{feasible set} is the set of points in $\mathbb{R}^k$ satisfying its
input distances to the frame.
When nonempty we call this set an \emph{orbit}.
Geometrically, it is either a single point on $A$ or a
$(k-a-1)$-dimensional sphere lying in a flat orthogonal to $A$. 
Whenever the input distances from a vertex $v$ to the
frame match $\sigma$, its optimal position $\sigma(v)$ lies in this orbit. Hence, $v$ is pinned down uniquely if $\sigma(v)\in A$ and
confined to its orbit if $\sigma(v)\notin A$.

However, if an input distance between a non-frame vertex $v$ and the frame does not match $\sigma$, then $\sigma(v)$ lies outside $v$'s feasible set, even when that set forms an orbit.
Since $\sigma$ is unknown, the frame alone cannot tell the algorithm which orbits contain $\sigma(v)$. To explicitly check them, the algorithm builds a
provisional \emph{guide placement} on $A$: the frame vertices keep their
positions, every non-frame vertex whose orbit is a single point on
$A$ is placed there, and every remaining vertex is placed at an
arbitrary frame point (Step~2 of \Cref{alg:geometric}). The guide differs from $\sigma$ only at those
vertices, which are placed outside $A$ by $\sigma$ or having a wrong input distance to the
frame in $\sigma$. The number of such vertices is small compared with $\kappa n$.
Using the guide, the algorithm tests each non-frame vertex $v$ that has an orbit.  It picks any point $p$ in the orbit and counts how many distances from $p$ to the guide do not match the input; call this count the \emph{score} of $p$. Because every point on $A$ is equidistant from the entire orbit, and the guide lies on $A$, every point in the orbit gets the same score. The algorithm accepts $v$'s orbit if its score is well below $\kappa n$, and rejects it otherwise (Step~3 of \Cref{alg:geometric}).

Suppose $\sigma(v)$ lies outside $v$'s orbit. Then some frame point on $A$ has different distances to $p$ and $\sigma(v)$, so the perpendicular bisector of $p$ and $\sigma(v)$ cannot contain $A$. By our choice of $A$, this bisector misses at least a $\kappa$-fraction of the vertices placed on $A$ by $\sigma$. For each missed vertex, $p$ and $\sigma(v)$ are at different distances from its optimal position, so at least one of them gets its input distance wrong. Together, $p$ and $\sigma(v)$ therefore have wrong distances to at least as many vertices in $\sigma$ as the bisector misses. Since $\sigma$ is optimal, moving $v$ to $p$ cannot reduce its wrong distances, so $p$ alone has at least half that many. Because the guide differs from $\sigma$ on far fewer than $\kappa n$ vertices, $p$ still gets a high score and is rejected.

The algorithm now splits the vertices into three groups. First, it keeps the frame vertices fixed. If a non-frame vertex $v$ has a low score and its orbit is a single point on $A$, that point must equal $\sigma(v)$, so the algorithm fixes $v$ there as well. Second, if a non-frame vertex $v$ has a low score and its orbit lies off $A$, we know that $\sigma(v)$ lies on that orbit. The algorithm cannot place these off-flat vertices independently: they can exist even when $\OPT = 0$, and arbitrary choices on their orbits could break distances among them. Instead, it places them within their orbits \emph{recursively}, using only the input distances among themselves (Step~4 of \Cref{alg:geometric}). Moving within an orbit preserves all distances to fixed vertices on $A$, so the recursion adds no extra disagreements in those pairs.
Third, the algorithm places every remaining vertex with an empty feasible set or a high score at the end. It places each such vertex $v$ independently to minimize
its disagreements with the fixed and recursively placed vertices ((Step~5 of \Cref{alg:geometric}; solved via polynomial systems in \Cref{lem:one-vertex}). Because the algorithm chooses a best position for $v$, it does no worse than placing $v$ at $\sigma(v)$. At $\sigma(v)$, $v$ keeps its exact optimal disagreements with the fixed vertices and can disagree with at most every recursively placed vertex. Even if every pair among the last-placed vertices is wrong, there are fewer than the square of their count.

\subparagraph*{Analysis.} To see why these extra disagreements are small, note that any vertex placed last either has a wrong input distance to the frame or has $\Omega(\kappa n)$ wrong distances in $\sigma$ (otherwise its orbit would pass the score test). This leaves at most $O_k(\OPT/(\kappa n))$ last-placed vertices. Meanwhile, every recursively placed vertex lies outside $A$ in $\sigma$, so there are far fewer than $\kappa n$ of them. Multiplying these two counts cancels $\kappa n$, leaving a tiny fraction of $\OPT$, and since $\OPT < \delta n^2$, the square of the last-placed count is also a tiny fraction of $\OPT$ (see 
\Cref{lem:cost}).

Each recursive call retains the current frame,  keeps all placed vertices within their orbits for that frame, and extends the frame to a
strictly larger flat. Starting from the empty frame of dimension $-1$,
there are at most $k+2$ levels. At most $k+1$ vertices are added to the
frame along any branch, so the algorithm makes $O_k(n^{k+1})$ calls in total and solves bounded-size subproblems exactly (see \Cref{sec:time} for the implementation and running-time analysis).

To establish the $(1+\varepsilon)$-approximation, we analyze the algorithm by backward induction on the frame dimension, from $k$ down to $-1$ (\Cref{prop:main}). At dimension $k$ (where the flat is all of $\mathbb{R}^k$) or at bounded size, the algorithm returns an exact optimum. If a recursive subproblem has a large optimum, the algorithm reduces it to Theorem~\ref{thm:mainadditive2} by adding many copies of each frame vertex to enforce the orbit constraints, achieving cost at most $(1+\varepsilon/2)$ times its optimum (\Cref{lem:dense}). Otherwise, the good guess fixes the on-flat vertices exactly, places the off-flat vertices recursively at a higher frame dimension, and adds at most an $\frac{\varepsilon}{2(k+2)}$-fraction of the optimum from the last-placed vertices. Across at most $k+2$ levels, these level-by-level errors add less than $\varepsilon/2$, yielding cost at most $(1+\varepsilon)\OPT$ at the root.

\medskip

Section~\ref{sec4:setup} makes frames, orbits and scores precise.
Section~\ref{sec:algorithm} states the algorithm.
Sections~\ref{sec:plan} prove that it works, and
Section~\ref{sec:time} bounds the running time.

\subsection{Setup and notation}\label{sec4:setup}

We first describe the geometric constraints which will be maintained by the recursion. After that we formulate the recursive subproblems and introduce the scores used in their analysis.

\subparagraph*{Frames and orbits.}Recall from Section~\ref{sec:prelims} that a frame is a set of affinely independent points spanning a flat. Here we attach vertices to these points, so we view a frame as a pair
$(W, f)$, where $W\subseteq V$, $|W|\leq k+1$, and $f:W\to\mathbb R^k$ is a placement such that the points $(f(w))_{w\in W}$ are affinely independent, and $\|f(w)-f(w')\|=M_{ww'}$, for all distinct $w,w'\in W$. We write $A_W=\operatorname{aff}(f(W))$ and $j=\dim A_W=|W|-1$. We allow the empty frame, with $A_\varnothing=\varnothing$ and $j=-1$. Moreover, when the placement is clear, we refer to the frame simply as $W$. A frame $(W',f')$ \emph{extends} $(W,f)$ if $W\subseteq W'$ and $f'|_W=f$.

To describe the constraints imposed by a frame, recall that the orbit of a point $q\in\mathbb R^k$ with respect to $W$ is
$O_W(q)=\bigl\{p\in\mathbb R^k:\|p-f(w)\|=\|q-f(w)\|\text{ for all }w\in W\bigr\}.$

For the algorithm, we also need the corresponding set defined by the input distances. For a vertex $v\in V\setminus W$, define its \emph{feasible set} by
\[
O_v^W=\bigl\{p\in\mathbb R^k:\|p-f(w)\|=M_{vw}\text{ for all }w\in W\bigr\}.
\]
Unlike $O_W(q)$, this set may be empty. 
If $q\in O_v^W$, then $O_v^W=O_W(q)$.
Thus every nonempty feasible set is an orbit. For the empty frame, both sets are $\mathbb R^k$. Moreover, extending the frame only adds constraints. If $W'$ extends $W$, then $O_v^{W'}\subseteq O_v^W$ for every $v\in V\setminus W'$.
The following observation describes how an orbit interacts with the flat spanned by its frame.

\begin{observation}
\label{obs:sphere}
Let $W$ be a nonempty frame. All points in an orbit have the same orthogonal projection onto $A_W$ and the same distance from $A_W$. Consequently, every point of $A_W$ is equidistant from all points in that orbit.
\end{observation}

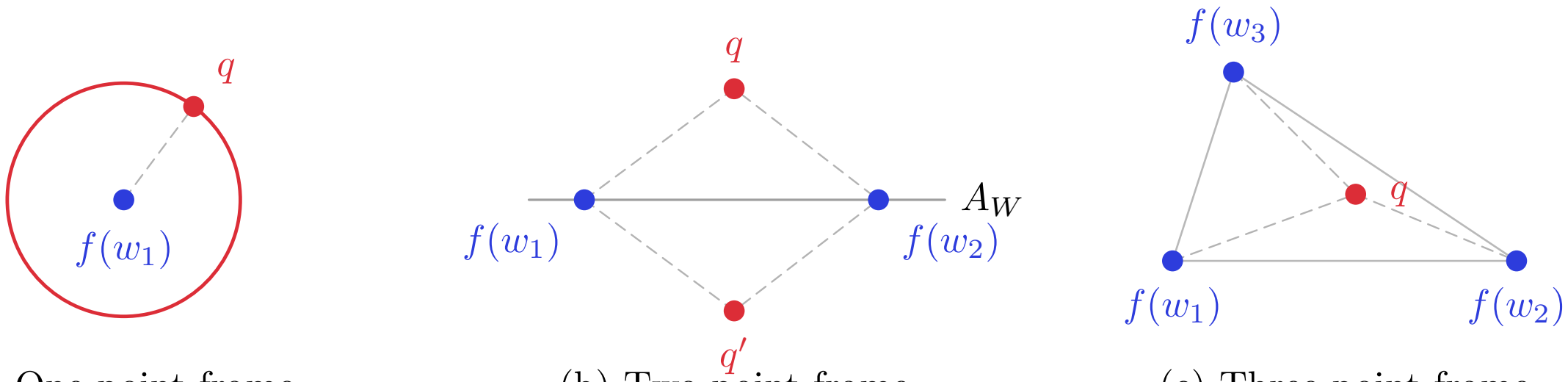
\begin{figure}[t]
\centering
\begin{tikzpicture}[x=1cm,y=1cm,font=\small,line cap=round,line join=round,framepoint/.style={circle,fill=newblue,inner sep=1.9pt},orbitpoint/.style={circle,fill=orbitred,inner sep=1.9pt},construction/.style={gray!60,densely dashed,line width=.45pt}]

% (a) One-point frame
\begin{scope}
\coordinate (a) at (2,.65);
\coordinate (q) at (2.63,1.49);
\draw[orbitred,line width=.9pt] (a) circle[radius=1.05];
\draw[construction] (a)--(q);
\node[framepoint,label={[text=newblue,label distance=1pt]below:$f(w_1)$}] at (a) {};
\node[orbitpoint,label={[text=orbitred]above right:$q$}] at (q) {};
\node at (2,-1.05) {(a) One-point frame};
\end{scope}

% (b) Two-point frame
\begin{scope}[xshift=5.5cm]
\coordinate (a) at (.65,.65);
\coordinate (b) at (3.3,.65);
\coordinate (q) at (2,1.65);
\coordinate (r) at (2,-.35);
\draw[gray!75,line width=.6pt] (.15,.65)--(3.9,.65) node[right,text=black] {$A_W$};
\draw[construction] (a)--(q)--(b) (a)--(r)--(b);
\node[framepoint,label={[text=newblue]below left:$f(w_1)$}] at (a) {};
\node[framepoint,label={[text=newblue]below right:$f(w_2)$}] at (b) {};
\node[orbitpoint,label={[text=orbitred]above:$q$}] at (q) {};
\node[orbitpoint,label={[text=orbitred]below:$q'$}] at (r) {};
\node at (2,-1.05) {(b) Two-point frame};
\end{scope}

% (c) Three-point frame
\begin{scope}[xshift=11cm]
\coordinate (a) at (.45,.1);
\coordinate (b) at (3.55,.1);
\coordinate (c) at (1,1.8);
\coordinate (q) at (2.1,.7);
\draw[construction] (a)--(q)--(b) (c)--(q);
\draw[gray!55,line width=.5pt] (a)--(b)--(c)--cycle;
\node[framepoint,label={[text=newblue]below:$f(w_1)$}] at (a) {};
\node[framepoint,label={[text=newblue]below:$f(w_2)$}] at (b) {};
\node[framepoint,label={[text=newblue]above:$f(w_3)$}] at (c) {};
\node[orbitpoint,label={[text=orbitred,label distance=2pt]right:$q$}] at (q) {};
\node at (2,-1.05) {(c) Three-point frame};
\end{scope}

\end{tikzpicture}
\caption{Orbits in $\mathbb R^2$. Blue points form the frame and red sets are orbits. A one-point frame can give a circle, and a two-point frame can give a mirror pair. Three noncollinear frame points determine a unique point.}
\label{sec4:orbitfigure}
\end{figure}

This follows by subtracting the squared-distance equations to determine the projection onto $A_W$, and then using any one equation to determine the distance from $A_W$. 
Figure~\ref{sec4:orbitfigure} illustrates these orbits in the plane.

\begin{lemma}\label{lem:reflection}
Let $p\ne q$ lie in the same orbit with respect to a frame $W$. Their perpendicular bisector contains $A_W$. Reflection across this bisector maps $p$ to $q$ and fixes $A_W$ pointwise.
\end{lemma}

\begin{proof}
Each frame point has the same distance to $p$ and $q$, so the bisector contains $f(W)$ and hence $A_W$. Thus the reflection across this bisector fixes it pointwise and maps $p$ to $q$.
\end{proof}

\begin{lemma}\label{lem:unique}
For every $q\in A_W$, we have $O_W(q)=\{q\}$. In particular, if $O_v^W$ meets $A_W$, it is a singleton contained in $A_W$.
\end{lemma}

\begin{proof}
By Observation~\ref{obs:sphere}, every point of $O_W(q)$ has projection $q$ onto $A_W$ and distance zero from $A_W$. It must therefore equal $q$. The second claim follows by choosing $q\in O_v^W\cap A_W$ and using $O_v^W=O_W(q)$.
\end{proof}

\subparagraph*{The recursive problem.}
\label{sec:instances}
The recursion maintains a frame of fixed vertices and places the remaining vertices within their feasible sets. Formally, a \emph{recursive instance} is a pair $(W,R)$, where $W$ is a fixed frame and $R\subseteq V\setminus W$ is a set of vertices such that $O_v^W$ is nonempty and disjoint from $A_W$ for every $v\in R$. A \emph{feasible placement} is a map $x:R\to\mathbb R^k$ which satisfies $x(v)\in O_v^W$ for all $v\in R$. Its cost is
\[
\Phi(x)=\bigl|\bigl\{\{u,v\}\in\tbinom{R}{2}:\|x(u)-x(v)\|\ne M_{uv}\bigr\}\bigr|.
\]
We write $m=|R|$ and let $\Phi^*$ denote the minimum cost of a feasible placement. Since the distances of $R$ to the frame are enforced to be correct (by the constraint $x(v)\in O_v^W$ for all $v\in R$), the objective counts only violated pairs within $R$. In particular, the initial instance is $(\emptyset,V)$, for which $\Phi$ is the original cost function and $\Phi^*=\mathrm{OPT}$.

\subparagraph*{Scores and defects.}\label{sec:scores}
To compare possible positions for a vertex, we count their disagreements with a given placement. Let $y:S\to\mathbb R^k$ be a placement of a vertex set $S$. For a vertex $v$ and a point $p\in\mathbb R^k$, define the \emph{score}
\[
b_y^S(v,p)=\bigl|\{u\in S\setminus\{v\}:\|p-y(u)\|\ne M_{uv}\}\bigr|.
\]
When $S=R$, we omit the superscript. For a feasible placement $x$ of $(W,R)$ and $v\in R$, define its \emph{defect} by $d_x(v):=b_x(v,x(v))$. Since each violated pair contributes to the defects of its two endpoints, we have $\sum_{v\in R}d_x(v)=2\Phi(x)$. Note that scores also describe the effect of changing a single position. For example, moving $v$ to a point $p\in O_v^W$, while keeping the other positions fixed, changes the cost by $b_x(v,p)-d_x(v)$. Such a move cannot improve an optimal feasible placement $\sigma$. Hence $d_\sigma(v)\leq b_\sigma(v,p)$ for every $v\in R$ and $p\in O_v^W$.

Scores have a simple \textit{stability} property.

Suppose, two placements $y,y'$ of $S$ differ on at most $t$ vertices, then $|b_y^S(v,p)-b_{y'}^S(v,p)|\leq t$. 
Indeed, changing the position of one vertex of $S$ affects at most one distance comparison in the score. 
Thus, a small number of incorrect positions changes each score by only a small amount.
We will use this property to analyze the scores the algorithm evaluates against a placement that contains some incorrect positions.

\subsection{The Algorithm}
\label{sec:algorithm}

For a recursive instance $(W,R)$, the procedure $\textsc{Solve}(W,R)$ constructs several feasible placements, called \emph{candidates}, and returns one of minimum cost. A candidate procedure may fail, in which case it returns \texttt{null}. 
Throughout this subsection, let $m=|R|$ and $j=\dim A_W$. The algorithm uses a cutoff $m_0$, an additive accuracy $\eta$, and thresholds $\kappa_b$, all depending only on $k$ and $\varepsilon$. We specify their values in the analysis. 
The original problem is solved by $\textsc{Solve}(\emptyset,V)$ ( Algorithm~\ref{alg:solve}).

\begin{algorithm}[H]
\caption{$\textsc{Solve}(W,R)$ for an instance $(W,R)$, with $j=\dim A_W$}
\label{alg:solve}
\begin{algorithmic}[1]
\If{$R=\emptyset$}
\State \Return the empty placement
\EndIf
\If{$|R|<m_0$}
\State \Return $\textsc{Exact}(W,R)$ \Comment{Section~\ref{sec:exact}}
\EndIf
\State $\mathcal X\gets\{\textsc{Dense}(W,R)\}$ \Comment{Section~\ref{sec:dense}}
\For{each $a$ with $j<a\leq k$, and each ordered sequence $w_1,\dots,w_{a-j}$ of distinct vertices of $R$}
\State Add $\textsc{Geometric}(W,R;\,w_1,\dots,w_{a-j})$ to $\mathcal X$ \label{line:geometric}\Comment{ \Cref{sec:geometric}; Algorithm~\ref{alg:geometric}}
\EndFor
\State $\mathcal X\gets\mathcal X\setminus\{\texttt{null}\}$
\State \Return $x\in\mathcal X$ minimizing $\Phi(x)$ \Comment{counts violated pairs in $R$}
\end{algorithmic}
\end{algorithm}

\medskip
We now describe the components of Algorithm~\ref{alg:solve}, starting with its base case.

\subsubsection{Exact solutions for bounded-size instances}
\label{sec:exact}

The procedure $\textsc{Exact}(W,R)$ enumerates every set $P\subseteq\binom{R}{2}$. For each $P$, it tests whether there is a feasible placement satisfying every pair in $P$. It returns such a placement for a feasible set $P$ of maximum size. Note that each test is a system of polynomial equations in at most $k|R|$ unknowns, which can be solved using the algorithms described in Appendix~\ref{A:algebraic}. We use this procedure only on instances whose size is bounded by a constant $m_0$ depending on $k$ and $\varepsilon$.

\medskip
We now describe the two candidate procedures used for larger instances, starting with the dense candidate.

\subsubsection{The dense candidate}
\label{sec:dense}

The procedure $\textsc{Dense}(W,R)$ handles the case when the
optimum value $\Phi^*$ of $(W,R)$ is large. In that case, morally, the additive approximation should yield a multiplicative approximation, but it is not directly adapted to handling the strict constraints enforced by the frame. Therefore, we modify the instance, using $2m$ copies of each frame vertex so as to make violations of its prescribed distances costly.

\begin{enumerate}
\item Construct an \emph{ordinary} EMVD instance on $R$ and $2m$ copies of each vertex in $W$. Let $\widehat V$ be its vertex set. Each pair is assigned the input distance between its original vertices, with distance zero between copies of the same vertex.

\item Let $s_\eta$ be the sample size required by the additive algorithm in \Cref{sec:additive} at accuracy $\eta$, rounded up to an integer. If $|\widehat V|<s_\eta$, solve this instance using $\textsc{Exact}(\emptyset,\widehat V)$. Otherwise, run the additive algorithm with accuracy $\eta$. Let $\psi$ denote the output. If its cost is at least $m^2$, return \texttt{null}.

\item Find an isometry $T$ of $\R^k$ that aligns $\psi$ with the frame $W$. If $W$ is empty, let $T$ be the identity map on $\R^k$. Otherwise, for each $w\in W$, pick a point holding the most copies of $w$ under $\psi$. Choose $T$ so that it maps each chosen point to $f(w)$. If no such isometry exists, return \texttt{null}.

\item For each $v\in R$, set $x(v)=T(\psi(v))$ if this point belongs to $O_v^W$. Otherwise, set $x(v)$ to any point of $O_v^W$. Return the resulting placement $x$.
\end{enumerate}

\subsubsection{A geometric candidate}
\label{sec:geometric}
The procedure $\textsc{Geometric}(W,R;\,w_1,\dots,w_{a-j})$ handles the small optimum case. It treats $w_1,\dots,w_{a-j}$ as a guess. The guess is that these vertices, added to the current frame, span the flat that contains almost all optimal points. This extended flat has dimension $a$. Algorithm~\ref{alg:geometric} summarizes the procedure.

\begin{algorithm}[H]
\caption{$\textsc{Geometric}(W,R;\,w_1,\dots,w_{a-j})$, called in line~\ref{line:geometric} of Algorithm~\ref{alg:solve}}
\label{alg:geometric}
\begin{algorithmic}[1]
\State Enlarge the frame $W$ by the guessed vertices to get $W'$ \Comment{Step 1; may fail}
\State Construct a guide placement $y:R\to A_{W'}$ \Comment{Step 2}
\State Use $y$ to partition $R$ into $Z$, $R'$ and $U$, and fix the positions of $Z$ \Comment{Step 3}
\State Place $R'$ using $\textsc{Solve}(W',R')$ \Comment{Step 4}
\State Place each $v\in U$ by minimizing $b_x^{Z\cup R'}(v,p)$ over $p\in O_v^W$ \Comment{Step 5}
\State \Return $x$
\end{algorithmic}
\end{algorithm}

We now describe the five steps of Algorithm~\ref{alg:geometric} in detail.

\medskip

\noindent \textbf{Step 1: Enlarge the frame.}
Add $w_1,\dots,w_{a-j}$ to the frame one at a time.
If $W$ is empty, place $w_1$ at the origin. To place each
remaining $w_i$, use the current frame, which consists of $W$ and the
vertices already added. If no point outside the affine hull of the current frame satisfies
all input distances from $w_i$ to the current frame, discard
this candidate.
Otherwise, by Observation~\ref{obs:sphere}, all points in the
feasible set have the same projection $c_i$ onto this affine hull
and lie at the same positive distance $h_i$ from it. Choose a
computable unit vector $e_i$ orthogonal to this affine hull and set
$f(w_i)=c_i+h_ie_i$.
The result is a frame $W'$ that extends $W$, with
$\dim A_{W'}=a$. Let $A'$ denote $A_{W'}$.
\medskip

\noindent \textbf{Step 2: The \emph{guide} placement.}
The \emph{guide placement} is a map $y: R\to A'$ that assigns
each vertex $v\in R$ a provisional position $y(v)$ on the enlarged
flat $A'$. We evaluate the score of a candidate position for $v$ with respect to this guide placement $y$ in
Step~3. For each new frame vertex $w_i$, set $y(w_i)=f(w_i)$.
For any other vertex $v$, $O^{W'}_v$ is the set of points that satisfy
its input distances to $W'$. If $A'\cap O^{W'}_v$ is nonempty,
set $y(v)$ to its unique point, given by Lemma~\ref{lem:unique}.
Otherwise set $y(v)=f(w_1)$. The guide may place a vertex on $A'$ even
when its position in the optimum lies outside $A'$.

\medskip

\noindent \textbf{Step 3: Check the feasible sets.} For each vertex $v\in R \setminus W'$, the input distances
to $W'$ determine the feasible set $O_v^{W'}$. We use the guide $y$
to check how well the points in this set satisfy the prescribed
distances from $v$ to the other vertices of $R$.

Include each $w_i$ in $Z$ and set $x(w_i)=f(w_i)$. For every other vertex $v\in R$, include $v$ in $U$ if
$O_v^{W'}$ is empty. Otherwise, choose any $p\in O_v^{W'}$ and
compute $b_y(v,p)$, the number of violated pairs between $v$ at $p$
and the other vertices at their guide positions. All guide positions
lie on $A'$. By Observation~\ref{obs:sphere}, each guide position is
at the same distance from every point of $O_v^{W'}$, so the score
does not depend on which point $p$ we choose. Use the score $b_y(v,p)$ as follows.

\begin{itemize}[leftmargin=1.5em]
\item If $b_y(v,p)\ge \kappa m/4$,
include $v$ in $U$ for placement in Step~5.
\item If $b_y(v,p)<\kappa m/4$ and $O^{W'}_v$ meets
$A'$, fix $x(v)$ at the unique point of $O^{W'}_v$ and include $v$ in $Z$.
\item If $b_y(v,p)<\kappa m/4$ and $O^{W'}_v$ is
disjoint from $A'$, include $v$ in $R'$, the set passed to recursion in Step $4$.
\end{itemize}

\noindent \textbf{Step 4: Recurse.}
For every $v\in R'$, the feasible set $O^{W'}_v$ is nonempty and
disjoint from $A'$, so $(W',R')$ is an instance. Call $\textsc{Solve}(W',R')$ to place the vertices in $R'$.
For each $v\in R'$, set $x(v)$ to the position returned for $v$.
The recursive call starts with the enlarged frame $W'$, whose affine
hull has dimension $a>j$.
The recursive call chooses a position in $O^{W'}_v$ for each
$v\in R'$ using the input distances between vertices of $R'$.
In Figure~\ref{fig:lineintro} the recursion chooses the sides of $u$ and $v$.

\medskip

\noindent \textbf{Step 5: Place the remaining vertices.} After the recursive call, place each $v\in U$ at a point $p\in O^W_v$
that minimizes $b_x^{Z\cup R'}(v,p)$. The feasible set $O^W_v$
enforces the distances to $W$. The score counts violations with the
vertices already placed in $Z\cup R'$.

Every returned candidate is a feasible solution of $(W,R)$. Since $W'$ extends $W$,
the new frame vertices satisfy their distances to $W$, and every other
vertex $v \in Z\cup R'$ is placed in $O^{W'}_v \subseteq O^W_v$.
Vertices of $U$ are placed directly in $O^W_v$.

We now analyze the Algorithm and prove its approximation guarantee.

\subsection{Approximation guarantee}
\label{sec:plan}

We first prove the approximation guarantee. Every recursive call of $\textsc{Solve}$ enlarges the frame. The frame dimension $j=\dim A_W$ increases strictly and lies between $-1$ and $k$. Thus the recursion has at most $k+2$ levels. When $j=k$, the flat $A_W$ is the entire space $\R^k$. No vertex can have a nonempty feasible set outside $A_W$, so $R$ is empty. We therefore prove the approximation guarantee by induction on $j$, from $j=k$ down to $j=-1$. Since each level of recursion adds a small error, we require a tighter approximation guarantee for deeper calls.

\begin{proposition}
\label{prop:main}
There exist constants $0<\varepsilon_k<\cdots<\varepsilon_{-1}<\varepsilon$ such that for every recursive instance $(W,R)$ with $j=\dim A_W$, $\textsc{Solve}(W,R)$ returns a solution of value at most $(1+\varepsilon_j)\Phi^*$ with probability at least $2/3$.
\end{proposition}

Theorem~\ref{thm:main} is the top-level case $(\emptyset, V)$, where $j = -1$ and $\varepsilon_{-1} < \varepsilon$.
We fix the exact values of $\varepsilon_j$ at the end of the analysis.

Fix a recursive instance $(W,R)$. Recall that $m=|R|$ and $\Phi^*$ is its optimal cost. Algorithm~\ref{alg:solve} collects candidate solutions in a set $\mathcal X$ and returns one of minimum cost. It constructs a dense candidate and a geometric candidate for each guessed sequence $w_1,\dots,w_{a-j}$, retaining only the successful outputs. Thus, it suffices to identify a candidate in $\mathcal X$ with cost at most $(1+\varepsilon_j)\Phi^*$ with probability at least $2/3$. We split the analysis into two cases, depending on whether the optimum is large or small. The threshold is $\delta m^2$, where $\delta>0$ is a small constant fixed later in terms of $k$ and $\varepsilon$.
When $\Phi^*\geq\delta m^2$, we show that the dense candidate satisfies this bound. When $\Phi^*<\delta m^2$, we show that at least one geometric candidate in $\mathcal X$ satisfies it.

\subparagraph*{Large optimum case.} The following lemma bounds the cost of the candidate returned by $\textsc{Dense}(W,R)$.

\begin{lemma}[Dense case]
\label{lem:dense}
If $m \ge m_0$ and $\Phi^* \ge \delta m^2$, then
with probability at least $2/3$, $\textsc{Dense}(W,R)$ returns a placement $x$  satisfying $\Phi(x) \le (1 + \varepsilon/2)\Phi^*$.
\end{lemma}

\begin{proof}
Fix an optimal solution $\sigma$.
Recall that the ordinary instance consists of the vertices in $R$ and $2m$ copies of each frame vertex in $W$.
Place every copy of a frame vertex $w$ at $f(w)$, and every $v \in R$ at $\sigma(v)$.
This realization of the ordinary instance violates only pairs inside $R$, so its optimum is at most $\Phi^*$.
The ordinary instance has at most $(2k+3)m$ vertices.

If Step~2 uses \textsc{Exact}, then its output $\psi$
has cost at most $\Phi^*$, since the augmented instance has optimum
at most $\Phi^*$.
Otherwise, Step~2 runs the additive algorithm with accuracy
$\eta = \varepsilon\delta / (2(2k+3)^2)$.
Since $\Phi^* \ge \delta m^2$, the additive error on the augmented
instance is at most $\varepsilon\Phi^*/2$.
Thus, in either case, with probability at least $2/3$, the output
$\psi$ has cost

\[
  c \le \Phi^* + \eta(2k+3)^2 m^2 \le (1 + \varepsilon/2)\Phi^* < m^2.
\]
The last step uses $\Phi^* < m^2/2$ and $\varepsilon \le 1$.
So step~2 succeeds.

Next, we look at where the copies of each frame vertex $w$.
Suppose no point holds more than $m$ of its $2m$ copies.
Then each copy disagrees with at least $m$ other copies.
Copies have input distance zero, so the copies alone give at least $m^2$ violated pairs, which is impossible.
Thus some point holds more than $m$ copies of $w$.
Two such majority points at a wrong distance would also give more than $m^2$ violated pairs.
Hence the majority points realize the distances between the frame points, and the isometry $T$ exists.

Finally, consider the repair in step~4.
An isometry preserves cost, so we may work with $T \circ \psi$.
Suppose $T(\psi(v)) \notin O^W_v$.
Then $v$ has a wrong distance to some frame point $f(w)$, so it violates its pairs with more than $m$ copies of $w$.
Moving $v$ into $O^W_v$ creates at most $m-1$ new violated pairs inside $R$.
We charge them to the violated pairs between $v$ and the copies of $w$.
Different moved vertices are charged to different pairs, so $\Phi(x) \le c$.
\end{proof}

\subparagraph*{Small optimum case.}
\label{sec:params}

Assume now that $m \ge m_0$ and $\Phi^* < \delta m^2$. Fix an optimal solution $\sigma$ of $(W,R)$. In this case, we analyze the steps of $\textsc{Geometric}$ (\Cref{alg:geometric}).

Recall that a geometric candidate partitions $R$ into three sets in Step~3.
The set $Z$ is fixed on the enlarged flat $A'$.
The set $R'$ is placed recursively in Step~4.
The remaining set $U$ is placed in Step~5.
Using $\sigma$, we identify one geometric candidate tried by the algorithm that satisfies three properties:

\begin{enumerate}
\item[P1.] Every vertex of $Z$ is placed at its position in the optimal solution $\sigma$.
\item[P2.] Every vertex $v\in R'$ satisfies $\sigma(v)\in O_v^{W'}$, so the restriction of $\sigma$ to $R'$ is feasible for the recursive call.
\item[P3.] Both $R'$ and $U$ are small enough that the additional violations stay within the error budget for this level.
\end{enumerate}

\medskip

\noindent\textbf{Choosing the enlarged flat.} Recall that $A_W$ is the flat spanned by the current frame $W$. We want a larger flat $A'\supseteq A_W$ that contains the optimal positions of most vertices in $R$. At the same time, every proper subflat of $A'$ containing $A_W$ must miss a sizable fraction of them. We measure this fraction using a threshold $\kappa_b$ for each dimension $b$. Since the empty flat has dimension $-1$, the index $b$ ranges from $-1$ to $k$. Let $\rho\in(0,1/256]$ be a small constant fixed later, and set $\kappa_b=\rho^{b+1}/2$. Since lower-dimensional flats have larger thresholds, the vertices outside $A'$ will be far fewer than the vertices missed by any such proper subflat.

\begin{lemma}
\label{lem:dominant}
There is a flat $A'\supseteq A_W$ of dimension $a$, where $j<a\leq k$, with the following properties. Let $L'=\{v\in R:\sigma(v)\in A'\}$ be the vertices whose optimal positions lie in $A'$, and set $\kappa=\kappa_{a-1}$.
\begin{enumerate}[label=(\roman*),leftmargin=2em]
\item Fewer than $2\rho\kappa m$ vertices of $R$ lie outside $L'$, and, in particular, $|L'|\geq3m/4$.
\item Every proper subflat of $A'$ containing $A_W$ misses the optimal positions of at least $\kappa|L'|$ vertices of $L'$.
\end{enumerate}
\end{lemma}

\begin{proof}
Start with the affine hull of $A_W$ and all optimal positions $\sigma(v)$ for $v \in R$, and keep all vertices of $R$.
While the current flat has a proper subflat $B \supseteq A_W$ of dimension $b$ that holds more than a $1 - \kappa_b$ fraction of the current vertices, replace the current flat by $B$ and keep only those vertices.
Vertices are counted with multiplicity if they share a position.
The dimension drops at every step, so the process stops at some flat $A'$ of dimension $a$.

A step to dimension $b$ discards fewer than $\kappa_b m$ vertices.
The dimensions reached are distinct and all at least $a$, so the total fraction of vertices discarded is less than
\[
  \sum_{b=a}^{k} \kappa_b
  < \frac{\kappa_a}{1-\rho}
  = \frac{\rho\kappa}{1-\rho}
  < 2\rho\kappa.
\]
Since $\kappa \le 1/2$ and $\rho \le 1/256$, we have $2\rho\kappa \le 1/4$, so at least $3m/4$ vertices remain in $L'$.
When the process stops, every proper subflat $B$ of $A'$ containing $A_W$ has dimension $b \le a-1$.
It therefore misses at least $\kappa_b |L'| \ge \kappa |L'|$ vertices of $L'$.
Finally, $L'$ is nonempty, and every $\sigma(v)$ lies outside $A_W$ because $(W,R)$ is an instance.
Thus $A' \ne A_W$, which gives $a > j$.
\end{proof}

From now on, we fix this flat $A'$, its dimension $a$, the set $L'$, and the threshold $\kappa = \kappa_{a-1}$.

\subparagraph*{Choosing the new frame vertices.}
The next lemma shows that $L'$ contains a sequence of $a-j$ vertices whose optimal positions extend $A_W$ to span $A'$, with no violated pairs among them and small defect in $\sigma$.

\begin{lemma}
\label{lem:sequence}
There exist vertices $w_1,\ldots,w_{a-j}$ in $L'$ whose optimal positions, together with $A_W$, affinely span $A'$. The realization $\sigma$ violates no input distance between any pair of these vertices. Each $w_i$ has defect $d_\sigma(w_i)\leq4\Phi^*/(\kappa m)$, meaning that $\sigma$ violates at most $4\Phi^*/(\kappa m)$ pairs in $R$ incident to $w_i$.
\end{lemma}

\begin{proof}
Choose $w_1, \ldots, w_{a-j}$ one at a time.
Before picking $w_i$, the affine hull of $A_W$ and $\sigma(w_1), \ldots, \sigma(w_{i-1})$ is a proper subflat of $A'$ containing $A_W$.
By Lemma~\ref{lem:dominant}, at least $\kappa |L'| \ge 3\kappa m/4$ vertices of $L'$ have their optimal positions outside this subflat.

We must avoid two groups of bad choices.
First, every violated pair in $R$ contributes to two defects, so $\sum_{v \in R} d_\sigma(v) = 2\Phi^*$.
Hence fewer than $\kappa m/2$ vertices of $R$ have defect greater than $4\Phi^*/(\kappa m)$.
Second, we exclude any vertex that has a violated pair in $\sigma$ with one of the previously chosen vertices.
At most $k+1$ vertices have been chosen so far, and each has defect at most $4\Phi^*/(\kappa m)$.
So at most $4(k+1)\Phi^*/(\kappa m)$ vertices are excluded this way.

Since $\Phi^* < \delta m^2$ and $\kappa \ge \kappa_{k-1} = \rho^k/2$, we can make this second count small compared with $\kappa m$ by taking $\delta \le \rho^{2k}/(2^{14}(k+2)^3)$. Then we have
\[
  \frac{4(k+1)\Phi^*}{\kappa m}
  < \frac{4(k+1)\delta}{\kappa^2}\,\kappa m
  \le \frac{\kappa m}{128}.
\]
In total, fewer than $\kappa m/2 + \kappa m/128 < 3\kappa m/4$ vertices are excluded, so a valid choice for $w_i$ remains.
Each step raises the dimension of the affine hull by one, so after $a - j$ steps the chosen positions and $A_W$ span $A'$.
\end{proof}
Algorithm~\ref{alg:solve} tries every sequence of $a - j$ distinct vertices in $R$ for every $a$ with $j < a \le k$.
The sequence $w_1, \ldots, w_{a-j}$ from Lemma~\ref{lem:sequence} is therefore among the sequences it tries.
We now analyze the corresponding call to $\textsc{Geometric}$ (\Cref{alg:geometric}).

\medskip

\subparagraph*{Frame alignment and guide errors (Steps~1--2)}

We first verify that Step~1 of \Cref{alg:geometric} succeeds on this sequence and places the new frame vertices at their optimal positions up to a rigid motion fixing $W$.

\begin{lemma}
\label{lem:frame}
On the sequence $w_1, \ldots, w_{a-j}$ from Lemma~\ref{lem:sequence}, Step~1 of Algorithm~\ref{alg:geometric} succeeds.
 There is an isometry $T$ fixing $A_W$ pointwise such that
$f(w_i) = T(\sigma(w_i))$ for every $i$ and $A_{W'} = T(A')$.
\end{lemma}

\begin{proof}
We align the vertices one by one.
When Step~1 adds $w_i$, assume that $f(w_l) = \sigma(w_l)$ for all $l < i$.
Because $\sigma$ solves $(W,R)$ and violates no pair $\{w_i, w_l\}$, the point $\sigma(w_i)$ satisfies all input distances to the current frame.
By Lemma~\ref{lem:sequence}, $\sigma(w_i)$ lies outside the affine hull of the current frame.
The feasible set of $w_i$ with respect to the current frame is therefore nonempty and disjoint from that affine hull, so Step~1 does not discard the candidate.

Both the algorithm's point $f(w_i)$ and $\sigma(w_i)$ belong to this feasible set.
If they differ and the current frame is nonempty, Lemma~\ref{lem:reflection} gives a reflection across their perpendicular bisector that maps $\sigma(w_i)$ to $f(w_i)$ while fixing every current frame point.
If the current frame is empty, a translation maps $\sigma(w_1)$ to $f(w_1)$.
Apply this isometry to $\sigma$ at each step.
Every step fixes $A_W$ and all previously aligned vertices.
Let $T$ be the composition of the isometries used in these steps.
Then $f(w_i) = T(\sigma(w_i))$ for every $i$, where $\sigma$ denotes
the original optimal placement. These points and $A_W$ span $T(A')$,
so $A_{W'} = T(A')$.
\end{proof}

Applying this isometry to $\sigma$ and $A'$ is harmless.
It fixes every point of $f(W)$, so $\sigma$ remains an optimal solution of $(W,R)$, and the image of $A'$ still satisfies Lemma~\ref{lem:dominant}.
We replace $\sigma$ and $A'$ by their images from now on.

\medskip
The next lemma bounds the number of errors in the \textit{guide} placement $y$ built in Step~2 of \Cref{alg:geometric}.

\begin{lemma}
\label{lem:guide}
Let $t = |\{v \in R \mid y(v) \ne \sigma(v)\}|$ be the number of vertices where the guide $y$ disagrees with $\sigma$.
Then $t \le \kappa m / 64$.
\end{lemma}

\begin{proof}
Every new frame vertex agrees with $\sigma$ by Lemma~\ref{lem:frame}.
Now take any other vertex $v \in L'$ such that $\sigma$ violates no input distance between $v$ and the new frame vertices.
Then $\sigma(v)$ lies in $A' \cap O_v^{W'}$.
By Lemma~\ref{lem:unique}, this intersection contains only one point, so Step~2 sets $y(v) = \sigma(v)$.

Therefore, a vertex with $y(v) \ne \sigma(v)$ either lies outside $L'$ or has a violated pair with some new frame vertex in $\sigma$.
By Lemma~\ref{lem:dominant} and $\rho \le 1/256$, fewer than $2\rho\kappa m \le \kappa m/128$ vertices lie outside $L'$.
By Lemma~\ref{lem:sequence} and the calculation in its proof, at most $4(k+1)\Phi^*/(\kappa m) \le \kappa m/128$ vertices violate a pair with a new frame vertex.
Adding the two counts gives $t \le \kappa m/64$.
\end{proof}

\medskip
\noindent \textbf{Correctness of Step~3 and feasibility for Step~4.}
Step~3 of \Cref{alg:geometric} places every vertex $v \in R \setminus W'$  into $Z$ or $R'$ whose feasible set $O_v^{W'}$ is nonempty and satisfies $b_y(v,p) < \kappa m/4$.
We show that for every such vertex, $O_v^{W'}$ contains $\sigma(v)$.

\begin{lemma}
\label{lem:freeze-correct}
 For the frame $W'$ and guide $y$ above, let $v \in R \setminus W'$.
Suppose $p \in O_v^{W'}$ satisfies $b_y(v,p) < \kappa m/4$.
Then $\sigma(v) \in O_v^{W'}$.
\end{lemma}

\begin{proof} Suppose for contradiction that $\sigma(v) \notin O_v^{W'}$.
Since $W'$ extends $W$, we have $p \in O_v^{W'} \subseteq O_v^W$, and $\sigma(v) \in O_v^W$ because $\sigma$ is a feasible solution of $(W, R)$.
By Lemma~\ref{lem:reflection}, their perpendicular bisector $H$ contains $f(W)$, and hence contains $A_W$.
Because $\sigma(v) \notin O_v^{W'}$, some new frame vertex has different distances to $p$ and $\sigma(v)$.
Its position lies on $A'$, so $H$ does not contain $A'$.

If $H \cap A'$ is empty, then all vertices of $L'$ have their optimal positions outside $H$.
Otherwise, $H \cap A'$ is a proper subflat of $A'$ containing $A_W$, so Lemma~\ref{lem:dominant} gives at least $\kappa |L'|$ vertices of $L'$ whose optimal positions lie outside $H$.
Excluding $v$ leaves at least $\kappa |L'| - 1$ vertices $u \in L' \setminus \{v\}$ with $\sigma(u) \notin H$.
For each such $u$, the distances $\|\sigma(u) - p\|$ and $\|\sigma(u) - \sigma(v)\|$ differ, so at most one equals $M_{uv}$.
Hence
\[
  b_\sigma(v,p) + b_\sigma(v,\sigma(v)) \ge \kappa |L'| - 1.
\]

Fixing $m_0 = 16\rho^{-k}$ gives $\kappa m \ge 8$ whenever $m \ge m_0$ (since $\kappa \ge \rho^k/2$), so $1 \le \kappa m/8$.
Together with $|L'| \ge 3m/4$, this yields $\kappa |L'| - 1 \ge 5\kappa m/8$.

Replacing $\sigma(v)$ by $p$ while keeping all other positions unchanged gives another solution of $(W,R)$, because $p \in O_v^W$.
Since $\sigma$ is optimal, we have $b_\sigma(v,p) \ge d_\sigma(v) = b_\sigma(v,\sigma(v))$, and therefore $b_\sigma(v,p) \ge 5\kappa m/16$.
By stability and Lemma~\ref{lem:guide},
\[
  b_y(v,p) \ge b_\sigma(v,p) - t \ge \frac{5\kappa m}{16} - \frac{\kappa m}{64} = \frac{19\kappa m}{64} > \frac{\kappa m}{4}.
\]
This contradicts the score test in Step~3.
\end{proof}

Lemma~\ref{lem:freeze-correct} gives properties~(P1) and~(P2).
For~(P1), every new frame vertex satisfies $x(v) = \sigma(v)$ by Lemma~\ref{lem:frame}.
Every other vertex $v \in Z$ has $O_v^{W'} = \{x(v)\}$, so Lemma~\ref{lem:freeze-correct} gives $x(v) = \sigma(v)$.
For~(P2), Lemma~\ref{lem:freeze-correct} gives $\sigma(v) \in O_v^{W'}$ for every $v \in R'$.
Hence the restriction of $\sigma$ to $R'$ is a feasible solution of $(W', R')$.

\medskip

\noindent\textbf{Cost of the geometric candidate. }
It remains to establish property~(P3) by bounding $|R'|$, $|U|$, and $\Phi(x)$.

\begin{lemma}
\label{lem:cost}
Let $\alpha \ge 0$.
Suppose the recursive call $\textsc{Solve}(W', R')$ in Step~4 of \Cref{alg:geometric} returns a solution of value at most $(1 + \alpha)$ times the optimum of $(W', R')$.
Then the geometric candidate $x$ satisfies
$\Phi(x) \le \left(1 + \alpha + \frac{\varepsilon}{2(k+2)}\right)\Phi^*.
$
\end{lemma}
\begin{proof}
We first bound $|R'|$ and $|U|$.
For every $v \in R'$, the set $O_v^{W'}$ contains $\sigma(v)$ and is disjoint from $A'$, so $\sigma(v) \notin A'$.
Thus $R' \subseteq R \setminus L'$, which gives $|R'| < 2\rho\kappa m$ by Lemma~\ref{lem:dominant}.

To bound $|U|$, consider any $v \in R \setminus W'$ with $d_\sigma(v) \le \kappa m/16$ that violates no input distance to the new frame vertices in $\sigma$.
Since $\sigma$ is feasible for $(W, R)$ and agrees with $W'$ on the new frame vertices, we have $\sigma(v) \in O_v^{W'}$.
By stability and Lemma~\ref{lem:guide},
\[
  b_y(v, \sigma(v)) \le d_\sigma(v) + t \le \frac{\kappa m}{16} + \frac{\kappa m}{64} = \frac{5\kappa m}{64} < \frac{\kappa m}{4}.
\]
Because every guide position lies on $A'$, Observation~\ref{obs:sphere} implies that every point of $O_v^{W'}$ has the same score against $y$, so $v$ passes Step~3 and stays outside $U$.
Consequently, every vertex in $U$ either satisfies $d_\sigma(v) > \kappa m/16$ or violates a pair with a new frame vertex in $\sigma$.
Since $\sum_{v \in R} d_\sigma(v) = 2\Phi^*$, at most $32\Phi^*/(\kappa m)$ vertices satisfy the former, and by Lemma~\ref{lem:sequence}, at most $4(k+1)\Phi^*/(\kappa m)$ satisfy the latter.
Summing the two bounds yields
$|U| \le \frac{4(k+9)\Phi^*}{\kappa m}.
$

We now compare $\Phi(x)$ with $\Phi^*$ across four classes of pairs in $R$.
\begin{enumerate}[label=(\arabic*),leftmargin=2em]
\item \emph{Pairs inside $Z$.}
Since $x(v) = \sigma(v)$ for all $v \in Z$, these pairs have the same violations in $x$ and $\sigma$.

\item \emph{Pairs between $Z$ and $R'$.}
Every $u \in Z$ satisfies $x(u) = \sigma(u) \in A'$, while every $v \in R'$ has both $x(v)$ and $\sigma(v)$ in $O_v^{W'}$.
By Observation~\ref{obs:sphere}, $x(v)$ and $\sigma(v)$ are equidistant from $x(u)$, so these pairs also have the same violations in $x$ and $\sigma$.

\item \emph{Pairs inside $R'$.}
Because the restriction of $\sigma$ to $R'$ is feasible for $(W', R')$, the optimum of $(W', R')$ is at most the number of pairs inside $R'$ violated by $\sigma$.
By hypothesis, Step~4 violates at most $(1+\alpha)$ times this optimum, adding at most $\alpha\Phi^*$ extra violations over $\sigma$.

\item \emph{Pairs incident to $U$.}
For each $v \in U$, Step~5 chooses $x(v) \in O_v^W$ to minimize $b_x^{Z \cup R'}(v, p)$.
Since $\sigma(v) \in O_v^W$ and $x = \sigma$ on $Z$,
\[
  b_x^{Z \cup R'}(v, x(v))
  \le b_x^{Z}(v, \sigma(v)) + b_x^{R'}(v, \sigma(v))
  \le b_\sigma^{Z}(v, \sigma(v)) + |R'|.
\]
Summing over $v \in U$, pairs between $U$ and $Z \cup R'$ add at most $|U||R'|$ extra violations over $\sigma$, while pairs inside $U$ contribute at most $\binom{|U|}{2} \le |U|^2$ violations.
\end{enumerate}

Combining all four classes gives
\[
  \Phi(x) \le (1 + \alpha)\Phi^* + |U|\bigl(|R'| + |U|\bigr).
\]
Substituting $|R'| < 2\rho\kappa m$, $|U| \le 4(k+9)\Phi^*/(\kappa m)$, and $\Phi^* < \delta m^2$, we obtain
\[
  |U|\bigl(|R'| + |U|\bigr)
  \le \left(8(k+9)\rho + \frac{16(k+9)^2\delta}{\kappa^2}\right)\Phi^*.
\]
We now set
  $\rho = \frac{\varepsilon}{2^{10}(k+2)^2}$ and 
$\delta = \frac{\varepsilon\rho^{2k}}{2^{14}(k+2)^3}$.
For $0 < \varepsilon \le 1$, these values satisfy the earlier requirements $\rho \le 1/256$ and $\delta \le \rho^{2k}/(2^{14}(k+2)^3)$.
Using $k + 9 \le 4(k+2)$ and $\kappa \ge \rho^k/2$, the two terms inside the parentheses are at most $\varepsilon/(32(k+2))$ and $\varepsilon/(16(k+2))$, respectively.
Their sum is at most $\varepsilon/(2(k+2))$, which proves the lemma.
\end{proof}

\subparagraph*{Completing the Analysis.}
We now combine the base case ($m < m_0$) with the large-optimum (\Cref{lem:dense}) and small-optimum (\Cref{lem:cost}) cases to prove \Cref{prop:main}.
\begin{proof}[Proof of Proposition~\ref{prop:main}]
The dense case gives relative error at most $\varepsilon/2$ by Lemma~\ref{lem:dense}.
Each recursive level adds at most $\varepsilon/(2(k+2))$ by Lemma~\ref{lem:cost}.
For $j = -1, \ldots, k$, we therefore set
\[
  \varepsilon_j = \frac{\varepsilon}{2} + \frac{(k-j)\varepsilon}{2(k+2)}.
\]
These constants satisfy $0 < \varepsilon_k < \cdots < \varepsilon_{-1} < \varepsilon$.

We induct on $j$, starting from $j = k$ down to $j = -1$.
If $j = k$, then $A_W = \R^k$.
Every vertex in $R$ must have a nonempty feasible set outside $A_W$, so $R$ is empty and $\textsc{Solve}(W,R)$ returns the empty solution.
If $m < m_0$, then $\textsc{Exact}(W,R)$ returns an optimal solution.

Now assume $m \ge m_0$.
If $\Phi^* \ge \delta m^2$, Lemma~\ref{lem:dense} shows that the dense candidate has value at most $(1 + \varepsilon/2)\Phi^* \le (1 + \varepsilon_j)\Phi^*$ with probability at least $2/3$.
If $\Phi^* < \delta m^2$, Algorithm~\ref{alg:solve} tries the sequence $w_1, \ldots, w_{a-j}$ from Lemma~\ref{lem:sequence}.
This sequence depends only on the fixed optimal solution $\sigma$ and not on any random choices.
Since $a > j$, the induction hypothesis applies to the recursive call $\textsc{Solve}(W', R')$ in Step~4.
With probability at least $2/3$, that call returns a solution of value at most $(1 + \varepsilon_a)$ times the optimum of $(W', R')$.
Applying Lemma~\ref{lem:cost} with $\alpha = \varepsilon_a$ gives a candidate of value at most $\bigl(1 + \varepsilon_a + \varepsilon/(2(k+2))\bigr)\Phi^*$.
Since $a \ge j + 1$, we have $\varepsilon_a + \varepsilon/(2(k+2)) \le \varepsilon_j$.

Each case relies on a single random event, either the additive call in Lemma~\ref{lem:dense} or the recursive call of the chosen geometric candidate.
We therefore need neither a union bound over candidates nor a product of probabilities along the recursion.
Since $\textsc{Solve}(W,R)$ returns a candidate of minimum value, the claim follows.
\end{proof}

\label{sec:time}

We now explain how to implement the algorithm and bound its running time. In Step~5 of Algorithm~\ref{alg:geometric}, we must minimize a vertex's score over its feasible set $O_v^W$, which may be infinite.
The following lemma reduces this search to many small polynomial systems.

\begin{lemma}[One-vertex optimization]
\label{lem:one-vertex}
Given a frame $W$, a vertex $v \in V \setminus W$, and positions
$y(u) \in \R^k$ for a subset $S \subseteq V \setminus \{v\}$. Then a point $p \in O_v^W$ minimizing $b_y^S(v,p)$ can be found by
solving at most $(|S|+1)^{k+1}$ polynomial systems.
Each system consists of up to $2k+2$ quadratic equations in $k$ unknowns.
\end{lemma}

\begin{proof}
For each $u \in S$, let
$C_u = \{p \in \R^k : \|p - y(u)\| = M_{uv}\}$
be the sphere of radius $M_{uv}$ centered at $y(u)$.
A point $p \in O_v^W$ satisfies the pair $\{u,v\}$ if and only if
$p \in C_u$, so minimizing $b_y^S(v,p)$ over $O_v^W$ means finding
a point of $O_v^W$ that lies on as many spheres $C_u$ as possible.

Let $p^* \in O_v^W$ achieve the minimum score, and let
$\mathcal{F} = \{C_u : u \in S,\; p^* \in C_u\}$.
We claim that some subfamily $\mathcal{F}' \subseteq \mathcal{F}$
of size at most $k+1$ has the same intersection as $\mathcal{F}$.
If $\mathcal{F}$ is empty, take $\mathcal{F}' = \emptyset$, whose
intersection is $\R^k$.
Otherwise, fix any $C_0 \in \mathcal{F}$ and subtract its equation
from the equation of every other sphere in $\mathcal{F}$.
The quadratic term $\|p\|^2$ cancels in each difference, leaving a
system of affine equations in $p \in \R^k$.
Because $p^*$ satisfies this system, it is consistent, so at most
$k$ of its equations imply all the others.
Taking $C_0$ together with the spheres producing those at most $k$
equations yields $\mathcal{F}' \subseteq \mathcal{F}$ with
$|\mathcal{F}'| \le k+1$ and
$\bigcap \mathcal{F}' = \bigcap \mathcal{F}$.

Every point $p \in O_v^W \cap \bigcap \mathcal{F}'$ therefore lies
in $\bigcap \mathcal{F}$, satisfies every pair in $S$ satisfied by
$p^*$, and has $b_y^S(v,p) \le b_y^S(v,p^*)$.
The algorithm enumerates all subfamilies
$\mathcal{F}' \subseteq \{C_u : u \in S\}$ of size at most $k+1$,
of which there are at most
$\sum_{r=0}^{k+1} \binom{|S|}{r} \le (|S|+1)^{k+1}$.
For each $\mathcal{F}'$, the condition
$p \in O_v^W \cap \bigcap \mathcal{F}'$ is a system of
$|W| + |\mathcal{F}'| \le 2k+2$ sphere equations in $k$ unknowns.
Testing feasibility for each subfamily and returning a sample point
of minimum score gives an optimal placement for $v$.
\end{proof}

Step~5 of \Cref{alg:geometric} applies \Cref{lem:one-vertex} with
$S = Z \cup R'$ for each $v \in U$.

Every other feasible-set query in \textsc{Geometric} and
\textsc{Dense} checks whether $A' \cap O_v^{W'}$, $O_v^{W'}$, or
$O_v^W$ is nonempty and returns a point if so.
Each such query is a single system in $k$ unknowns, consisting of
at most $k+1$ sphere equations and, for $A' \cap O_v^{W'}$, at most
$k$ linear equations.
We test feasibility via Theorem~\ref{thm:solvingequations} and
extract a point from each nonempty system using the cell-sampling
procedure described in Appendix~\ref{A:algebraic}.

\subparagraph*{Running time.}
The root call begins with the empty frame of dimension $-1$, and
each recursive call strictly increases the frame dimension up to at
most $k$, so the recursion tree has at most $k+2$ levels.
Every node in the recursion tree is reached from the root by a
strictly increasing sequence of frame dimensions in
$\{0, 1, \dots, k\}$; there are at most $2^{k+1}$ such sequences,
including the empty sequence at the root.
For a fixed sequence with final frame dimension
$d \in \{-1, 0, \dots, k\}$, the algorithm adds $d + 1 \le k+1$
frame vertices along the path, giving at most $n^{d+1} \le n^{k+1}$
ordered vertex tuples.
Since each such sequence and vertex tuple yields at most one
recursive call and at most one geometric candidate in
\Cref{alg:geometric}, the entire execution makes at most
$2^{k+1} n^{k+1}$ recursive calls and constructs at most as many
geometric candidates.

We now bound the work per call and per candidate, excluding
recursive subcalls.
A call with $m = |R| = 0$ returns immediately, and a call with
$0 < m < m_0$ invokes $\textsc{Exact}$.
Since $m_0$ and $s_\eta$ depend only on $k$ and $\varepsilon$,
every call to $\textsc{Exact}$ (whether for $m < m_0$ or in Step~2
of $\textsc{Dense}$ on fewer than $s_\eta$ vertices) receives
$O_{k,\varepsilon}(1)$ vertices; it therefore enumerates
$O_{k,\varepsilon}(1)$ subsets of pairs and tests each via
$O_{k,\varepsilon}(1)$ quadratic equations in
$O_{k,\varepsilon}(1)$ unknowns.
When $m \ge m_0$, the call runs $\textsc{Dense}$ once on an
augmented instance of at most $(2k+3)n$ vertices with accuracy
$\eta$ and distances of bit-length at most $\tau$.
Because $\eta$ depends only on $k$ and $\varepsilon$, the additive
algorithm in Step~2 of $\textsc{Dense}$ runs in
$\poly_{k,\varepsilon}(n,\tau)$ time, while Steps~3--4 of
$\textsc{Dense}$ compute one isometry and perform $O(n)$
feasible-set queries.
Each geometric candidate extends the frame in Step~1 of
\Cref{alg:geometric}, performs $O(n)$ feasible-set queries and
$O(n^2)$ pairwise score checks in Steps~2--3 of
\Cref{alg:geometric}, and invokes Lemma~\ref{lem:one-vertex} at
most $n$ times in Step~5 of \Cref{alg:geometric}.
Since $|S| \le n-1$, each invocation of Lemma~\ref{lem:one-vertex}
solves at most $n^{k+1}$ polynomial systems of up to $2k+2$
quadratic equations and scores each resulting point against at most
$n$ centers; evaluating the objective $\Phi(x)$ of each dense or
geometric candidate takes $O(n^2)$ pairwise distance checks.
Combining these bounds with the $2^{k+1} n^{k+1}$ bound on calls
and candidates, the entire execution spends
$\poly_{k,\varepsilon}(n,\tau)$ time in the additive algorithm and
performs $\poly_{k,\varepsilon}(n)$ algebraic queries, each with
$O_{k,\varepsilon}(1)$ variables and equations.

\medskip

Now we have all the ingredients required to conclude the proof of
Theorem~\ref{thm:main}.

\begin{proof}[Proof of Theorem~\ref{thm:main}]
Run $\textsc{Solve}(\emptyset, V)$ on the instance $(\emptyset, V)$, where $j = -1$, $O_v^{\emptyset} = \mathbb{R}^k$ for all $v \in V$, and $\Phi^* = \OPT$.
By Proposition~\ref{prop:main} and $\varepsilon_{-1} < \varepsilon$, this call returns a realization in $\mathbb{R}^k$ of cost at most $(1 + \varepsilon_{-1})\OPT \le (1 + \varepsilon)\OPT$ with probability at least $2/3$.
By the running-time analysis above, the execution spends $\mathrm{poly}_{k,\varepsilon}(n,\tau)$ time in the additive algorithm and performs $\mathrm{poly}_{k,\varepsilon}(n)$ algebraic queries, each with $O_{k,\varepsilon}(1)$ variables and equations.
Resolving each query via the real algebraic geometry procedures of Appendix~\ref{A:algebraic} yields a total running time of $\mathrm{poly}_{k,\varepsilon}(n,\tau)$.
\end{proof}

\section{Lower Bounds}
\label{sec:euclidean-log-hardness}

In this section, we prove the following theorem.

\lowerbound*

The input lengths will be represented by their squared values (i.e., we are given a matrix with entries $D_{uv} = M_{uv}^2$). For a symmetric matrix $D$ with zeroes on the diagonal, a set $V$ of $n$ labels and a realization $r$ for $V$, write
\[
  \operatorname{OPT}_k(D)=
  \min_{r:V\to\mathbb R^k}
  \bigl|\{\{u,v\}\in\tbinom{V}{2}:
      \|r(u)-r(v)\|_2^2\ne D_{uv}\}\bigr|.
\]
Vertices with distinct labels may occupy the same point.

\subparagraph*{Exact Set Cover.} 
We prove the theorem by reducing from the exact-cover form of Set Cover hardness stated in~\cite[Theorem~5.1, full version]{CohenAddadEtAl24}.
There are absolute constants $\gamma>0$ and $A\ge 1$ such that the following decision problem is NP-hard. The input consists of a universe $U$ of size $u$, a family $S_1,\ldots,S_m$ covering $U$, and an integer $\ell\ge 1$, with $m\le u^A$. In the YES case, some $\ell$ sets cover each element exactly once. In the NO case, every cover has size at least $\gamma\ell\log u$. 
Both the exactness in the YES case and the polynomial bound on $m$ hold in the Set Cover construction of Dinur and Steurer~\cite[Section~6.2, full version]{DinurSteurer14}. 

\subparagraph*{Encoding a cover by distances.}
Let $C\in\{0,1\}^{u\times m}$ be the incidence matrix, with $C_{at}=1$ if $a\in S_t$. An exact cover $T$ has an indicator vector $x=\mathbf 1_T$ satisfying $Cx=\mathbf 1$. We encode the equations $x_t=0$ for sets and $(Cx)_a=1$ for each element $a$. An exact cover violates only the $\ell$ equations corresponding to its chosen sets. Conversely, for any real vector $x$, its nonzero coordinates cover every element whose equation is satisfied. We implement each equation by specifying two distances from a single point $z$ to opposite anchors.

We index the equations by the disjoint union $I=[m]\sqcup U$ and write them as $\langle h_i,x\rangle=b_i$, where
\[
   (h_t,b_t)=(e_t,0)\quad(t\in[m]),\qquad
   (h_a,b_a)=(C_{a,*},1)\quad(a\in U).
\]
Here $e_t$ is the $t$th standard basis vector and $C_{a,*}$ is viewed as a vector in $\mathbb R^m$ indicating to which sets element $a$ belongs. The points or labels we wish to embed are an origin point $o$, one point $z$, and two ``anchor'' points $p_i^+,p_i^-$ for each $i\in I$. Thus $n=2(m+u)+2$. Fix any $k$ with $m+1\le k\le n-1$ and identify $\mathbb R^m$ with the first $m$ coordinates of $\mathbb R^k$.

Give the labeled points reference positions $q(o)=0$ and $q(p_i^\sigma)=\sigma h_i$ for $\sigma\in\{+1,-1\}$. For each pair of distinct labels $v,w$ among $o$ and the anchor points, fix $D_{vw}=\|q(v)-q(w)\|_2^2$. Set $Q=m+3$ and fix the remaining entries as
\begin{equation}
  D_{zo}=Q,\qquad
  D_{z p_i^\sigma}=Q+\|h_i\|_2^2-2\sigma b_i
  \qquad (i\in I,\ \sigma\in\{+1,-1\}).
  \label{eq:edm-signed-targets}
\end{equation}
Only the squared distances are given 
as input to the problem. Each anchor coordinate is in $\{-1,0,1\}$, so the target squared distance between any two anchor points, or between an anchor point and the origin, are integers of at most $4m$.
The remaining target distances (involving $z$) are positive integers at most $2m+5$. The reduction therefore runs in polynomial time, and every squared target distance has $O(\log n)$ bits.

\subparagraph*{Completeness.}
Suppose $T$ is an exact cover of size $\ell$. Place all anchors at their reference positions $q$ and assign $z$ to the point
\[
       q(z)=(\mathbf 1_T,\sqrt{Q-\ell},0,\ldots,0)\in\mathbb R^k .
\]
Since $\ell\le m$, this point is well defined and $\|q(z)\|_2^2=Q$. For either sign, its squared distance to $p_i^\sigma$ is $Q+\|h_i\|_2^2-2\sigma\langle h_i,\mathbf 1_T\rangle$. Hence distances $D_{zp_i^{\sigma}}$ in~\eqref{eq:edm-signed-targets} are satisfied for both signs when $\langle h_i,\mathbf 1_T\rangle=b_i$, and both unsatisfied otherwise. Every element equation holds because $T$ covers each element exactly once. The only failed equations are $x_t=0$ for $t\in T$. Thus this placement has exactly $2\ell$ disagreements.

\subparagraph*{Soundness.}
We show that any realization with $E$ disagreements yields a set cover of size at most $E$.  Let $r$ be such a realization.  First mark a subset $J\subseteq I$ as follows.  For each violated distance involving an anchor point, mark the index of one incident signed anchor point:  Choose either one if both endpoints are signed anchor points and mark $i$ for each violated pair $\{z,p_i^\sigma\}$. The pair $\{z,o\}$ requires no mark. Each violated pair contributes at most one index, so $|J|\le E$.  We claim that we can find a set cover using at most $|J|$ sets.

All distances among $o$ and anchor points with indices outside $J$ are correct. A rigid motion $F$ maps these labeled points to their reference positions.  Write $y = F(r(z))$ and let $x$ be the first $m$ coordinates of $y$.  
For $i\notin J$, both distances from $z$ to $p_i^+$ and $p_i^-$ are correct. Subtracting their squares cancels $\|z\|_2^2$ and gives
\[
  4\langle h_i,x\rangle
  =\|y-q(p_i^-)\|_2^2-\|y-q(p_i^+)\|_2^2
  =D_{z p_i^-}-D_{z p_i^+}=4b_i .
\]
Thus every unmarked equation holds, even if the prescribed distance from $z$ to $o$ is violated. 

Select $S_t$ for every $t \in J \cap[m]$.  If an element $a$ is still uncovered, then every set containing $a$ has an unmarked index $t$, and hence $x_t = 0$.  Thus, $(Cx)_a = 0$.  Since every unmarked element satisfied $(Cx)_a = 1$, the element $a$ must be marked.  For each such uncovered element, add one set containing it.  The resulting cover has size at most $|J\cap[m]|+|J\cap U|=|J|\le E$.

\subparagraph*{The approximation gap.}
In a YES instance $\operatorname{OPT}_k(D)\le 2\ell$, whereas in a NO instance $\operatorname{OPT}_k(D)\ge\gamma\ell\log u$. Since $n=2(m+u)+2$ and $m\le u^A$, there is an absolute $K$ with $\log n\le K\log u$ for $u\ge2$. Choose $0<c<\gamma/(2K)$. A $c\log n$-approximation would return a cost strictly below the NO lower bound on every YES instance and would therefore distinguish the two cases. We may take $k=n-1$ throughout. Every configuration of $n$ points has affine dimension at most $n-1$, so the same gap holds when the realizing dimension is unrestricted. 

\smallskip
This concludes the proof of Theorem~\ref{thm:euclidean-log-hardness}.

\section{Conclusion}

We gave a randomized PTAS for Euclidean Metric Violation Distance (EMVD) in every fixed dimension. When the dimension is part of the input, approximating the optimum within a factor of $c\log n$ is NP-hard for some constant $c>0$.
What approximation guarantees are possible when $k$ grows slowly with $n$? For example, even for fixed $k$, can we obtain a PTAS whose running time is polynomial in the input size with degree independent of $\varepsilon$? 
A simpler algorithm for the plane would also be of practical interest, particularly one that avoids the algebraic enumeration in our additive scheme.

Another direction is to study how the choice of error measure affects approximability. Anderson, Bakshi, and Hopkins~\cite{AndersonBakshiHopkins26} gave an additive approximation scheme for minimizing the sum of squared errors in the pairwise lengths. Does this $\ell_2$ objective admit a multiplicative PTAS in every fixed dimension? For measured distances, one can also retain the disagreement objective while allowing a small relative error on every pair. For example, given a tolerance parameter $\gamma>0$, we could count $\{u,v\}$ as a violation only when $|\|r(u)-r(v)\|_2-M_{uv}|>\gamma M_{uv}$. Does this problem admit a PTAS for fixed $k$ and $\gamma$? 
Already in the plane, allowing a small tolerance in the distances to three noncollinear frame vertices can leave a whole region of possible positions for a fourth vertex.

\bigskip
\noindent\textbf{Acknowledgment.} The authors thank Euiwoong Lee for helpful discussions during the early stages of this work.

\bigskip

\noindent \textbf{AI Statement.} The authors came up with most of the ideas behind both the additive and the multiplicative approximation algorithms, but discussions with AI (ChatGPT Astra, Sol) were instrumental in refining these ideas and making them work. The lower bounds were mostly obtained by the AI with little supervision. The AI provided initial drafts of some of the arguments, but the authors substantially revised the writing to improve the exposition.

\bibliographystyle{alphaurl}
\bibliography{ref}

\newpage
\appendix

\section{Algorithms in real algebraic geometry}\label{A:algebraic}

 A model result that we use is summarized by the following theorem.

\begin{theorem}\label{thm:solvingequations}{\cite[Algorithm~13.12, Theorem~13.13]{basu1997computing}}
    Let $\Phi$ be a formula of the type $\exists x_1, \ldots , x_n \in \mathbb{R},\  \varphi(x_1, \ldots, x_n)$ where $\varphi$ is a quantifier-free formula consisting of polynomial equations, inequalities and Boolean operators. Then one can decide the truth of $\Phi$ in time $(sd)^{O(n)}\poly(\tau)$, where $s$ is the number of (in)equations in $\varphi$, $d$ their maximal degree, and $\tau$ an upper bound on the bitsize of their coefficients.
\end{theorem}

In particular, when the number of variables is constant, which will always be the case in this article, the truth of such a formula can be decided in polynomial time. The way this algorithm works (\cite[Algorithms~11.1, 11.54]{basu1997computing}) is by applying \emph{quantifier elimination}, i.e., computing a formula equivalent to $\Phi$ but with no existential quantifiers. 

The set of solutions to a (potentially existentially-quantified) system of polynomial (in)-equations is called a \emph{semi-algebraic set}, or \emph{semi-algebraic variety}. In some cases, we also need to compute some solution for such a system of polynomial equations. As is well-known, such solutions typically cannot be written in closed form, but one can still encode such a solution
using \emph{real univariate representations}, as described in~\cite[Section~12.4]{basu1997computing}: this is a real single-variable polynomial $f$, some data representing a single root of $f$, called its $\emph{Thom encoding}$~\cite[Definition~2.29]{basu1997computing}, and a set of real single-variable polynomials $g_0, \ldots, g_k$, which together represent the point $(\frac{g_1(t)}{g_0(t)}, \ldots , \frac{g_k(t)}{g_0(t)})$ in $\mathbb{R}^k$. Such a real univariate representation can also be provided as an input to our algorithms: they will be handled seamlessly by our real algebraic geometric primitives as long as the degree and number of variables is constant and the bit length is bounded by $\tau$.

We will also use the following strengthening of Theorem~\ref{thm:solvingequations}. Let $P_1, \ldots, P_s$ denote a set of polynomials over $\mathbb{R}^n$, of degree at most $d$. The signs of these polynomials induce a collection of varieties in $\mathbb{R}^n$, which we call an \emph{arrangement}. A \emph{cell} is a (semi-algebraically) connected component $C \subseteq \mathbb{R}^n$ of this arrangement, i.e., a cell $C$ is such that all the elements $c$ in $C$ have the same sign vector $(\textrm{sign}(P_1(c)), \ldots, \textrm{sign}(P_s(c)))$, where each sign belongs to $\{+,-,0\}$. In this situation, Basu, Pollack and Roy~\cite[Theorem~13.13]{basu1997computing} show that the number of cells is bounded by $(sd)^{O(n)}$, and that one can compute one element in each cell (in the above sense) in time $\poly_{n,d}(s,\tau)$. Such an arrangement and choice of points are pictured in Figure~\ref{F:arrangement}.

\end{document}